%% file: main.tex
\documentclass[aip,cha,reprint,amsmath,amssymb,nofootinbib,floatfix]{revtex4-2}
\usepackage{graphicx,bm,booktabs,amsthm,url}
\usepackage[most]{tcolorbox}
\usepackage{array}
\usepackage{colortbl}
\definecolor{lbblue}{RGB}{225,236,250}
\definecolor{ubred}{RGB}{252,226,226}
\newtcolorbox{ideabox}[2][]{breakable,enhanced,colback=blue!4,colframe=blue!45!black,boxrule=0.5pt,arc=1.5pt,
  left=5pt,right=5pt,top=4pt,bottom=4pt,fontupper=\small,title={#2},fonttitle=\small\bfseries,
  coltitle=blue!45!black,colbacktitle=blue!4,titlerule=0pt,toptitle=1pt,bottomtitle=0pt,#1}
\newtcolorbox{draftbox}{breakable,enhanced,colback=red!4,colframe=red!60!black,boxrule=0.5pt,arc=1.5pt,
  left=5pt,right=5pt,top=3pt,bottom=3pt,fontupper=\small,before upper=\raggedright}
\newtheorem{theorem}{Theorem}
\newtheorem{lemma}{Lemma}
\newtheorem{proposition}{Proposition}

\newcommand{\R}{\mathbb{R}}

\newcommand{\fpath}[1]{\texttt{\detokenize{#1}}}
\newcommand{\E}{\mathbb{E}}
\ifdefined\leanfinal\else\def\leanfinal{true}\fi
\def\leanfinalTRUE{true}

\begin{document}

\title{The critical connectivity of Kuramoto networks is $0.6929077\ldots$}

\author{Kevin P. O'Keeffe}
\email{kevin.p.okeeffe@gmail.com}
\affiliation{Starling Research Institute, Seattle, WA 98112, USA}

\date{\today}


\begin{abstract}
Networks of identical Kuramoto oscillators synchronize when they are densely wired: once every
oscillator is coupled to more than a critical fraction $\mu_c$ of the others, synchrony is the only stable
state. That fraction was known only to lie between $0.6929$ and $0.717$. Here we prove that the lower end
is exact. The threshold is an algebraic number, set by networks whose oscillators gather in four groups a
quarter turn apart, three of them split slightly in two. The hardest cases lie at and near square states, in which every oscillator sits a whole number of quarter turns from every other. Square states other than synchrony can pass every second-order test of stability, yet a cubic calculation shows they are never stable. Certificates checked in exact
arithmetic rule out all other states. The same number also governs the dynamics: above it, every network is globally synchronizing, with almost every initial condition ending in synchrony. Dense Kuramoto networks therefore have a sharp threshold for synchrony,
known exactly.
\end{abstract}

\maketitle

\begin{quotation}
\noindent\textbf{How many links does a network of identical Kuramoto oscillators need before every
stable state is synchronous? Counted as the share of the other oscillators each one must be linked to,
the answer was conjectured to be $3/4$. It is not a simple fraction at all: we prove that it is
$0.6929077\ldots$, a root of a polynomial of degree eight. Just below that value, carefully built networks
can hold a stable state that is not synchronous. Above it none can, and every such network is globally synchronizing: almost every starting state ends in synchrony. A short hand calculation handles the states whose oscillators all sit at the corners of a
square. For all the others, the proof sorts the candidate states by how far they are from such a square, a distance we call the fourth defect $D_4$, splits them into patches and, for each patch, writes down an inequality showing that no state in it is stable. A computer verifies every one of
these inequalities, tens of millions of checks in all, in exact arithmetic with no rounding.}
\end{quotation}

\begin{table*}
\caption{Bounds on the critical connectivity $\mu_c$, updated from Ref.~\onlinecite{OKeeffeUB}. Lower bounds (left) are networks with stable
nonsynchronous states; upper bounds (right) are theorems that sync must win. All upper bounds after
2021 concern local minima of the energy; Refs.~\onlinecite{KST2021,OKeeffeAG} also prove convergence to
sync from almost every initial condition, at $3/4$ and $0.717$, and Theorem~\ref{thm:main}(b) extends this to $\mu_0$. WSG networks are the nearest-neighbor
rings of Wiley, Strogatz and Girvan~\cite{WSG2006}.}
\label{tab:history}
\small
\centering
\setlength{\tabcolsep}{2.8pt}
\begin{tabular}{@{\extracolsep{0pt}}>{\columncolor{lbblue}[\tabcolsep][1.5\tabcolsep]}l>{\columncolor{lbblue}[1.5\tabcolsep][1.5\tabcolsep]}l>{\columncolor{lbblue}[1.5\tabcolsep][1.5\tabcolsep]}l>{\columncolor{lbblue}[1.5\tabcolsep][\tabcolsep]}l|>{\columncolor{ubred}[\tabcolsep][1.5\tabcolsep]}l>{\columncolor{ubred}[1.5\tabcolsep][1.5\tabcolsep]}l>{\columncolor{ubred}[1.5\tabcolsep][1.5\tabcolsep]}l>{\columncolor{ubred}[1.5\tabcolsep][\tabcolsep]}l}
\hline\hline
\multicolumn{4}{>{\columncolor{lbblue}}c|}{lower bounds} & \multicolumn{4}{>{\columncolor{ubred}}c}{upper bounds}\\
year & bound & method & ref. & year & bound & method & ref.\\
\hline
2012 & $\mu_c\ge0.6809$ & \parbox[t]{0.22\textwidth}{\raggedright twisted states on rings} & \onlinecite{Taylor2012,WSG2006} &
2012 & $\mu_c\le0.9395$ & \parbox[t]{0.22\textwidth}{\raggedright necessary condition for stable fixed points} & \onlinecite{Taylor2012}\\
2015 & $\mu_c\ge0.6818$ & \parbox[t]{0.22\textwidth}{\raggedright lexicographic product of WSG and complete graphs} & \onlinecite{CanaleMonzon2015} &
2019 & $\mu_c\le0.7929$ & \parbox[t]{0.22\textwidth}{\raggedright landscape analysis} & \onlinecite{Ling2019}\\
2020 & $\mu_c\ge0.6828$ & \parbox[t]{0.22\textwidth}{\raggedright twinning on WSG networks} & \onlinecite{TSS2020} &
2020 & $\mu_c\le0.7889$ & \parbox[t]{0.22\textwidth}{\raggedright refined estimates} & \onlinecite{LuSteinerberger2020}\\
2021 & $\mu_c\ge0.6838$ & \parbox[t]{0.22\textwidth}{\raggedright optimal circulants} & \onlinecite{Yoneda2021} &
2021 & $\mu_c\le3/4$ & \parbox[t]{0.22\textwidth}{\raggedright order parameters $\rho_1,\rho_2$} & \onlinecite{KST2021}\\
2022 & $\mu_c\ge11/16$ & \parbox[t]{0.22\textwidth}{\raggedright eight-cluster construction} & \onlinecite{Canale2022} &
2026 & $\mu_c<3/4$ & \parbox[t]{0.22\textwidth}{\raggedright nonlinear stability, no estimate} & \onlinecite{LZ2026}\\
2026 & $\mu_c\ge\mu_0=0.6929077\ldots$ & \parbox[t]{0.22\textwidth}{\raggedright split four-cluster states} & \onlinecite{OKeeffeLB} &
2026 & $\mu_c\le0.717$ & \parbox[t]{0.22\textwidth}{\raggedright trial rotation + certificates} & \onlinecite{OKeeffeUB}\\
 & & & & 2026 & $\mu_c,\mu_g\le\mu_0$ & \parbox[t]{0.22\textwidth}{\raggedright independent proof, Lean} & \onlinecite{Huang2026}\\
 & & & & this work & $\mu_c\le\mu_0$ & \parbox[t]{0.22\textwidth}{\raggedright kernel and moment certificates} & \\
\hline\hline
\end{tabular}
\end{table*}

\begin{figure}[t]
\centering
\includegraphics[width=\columnwidth]{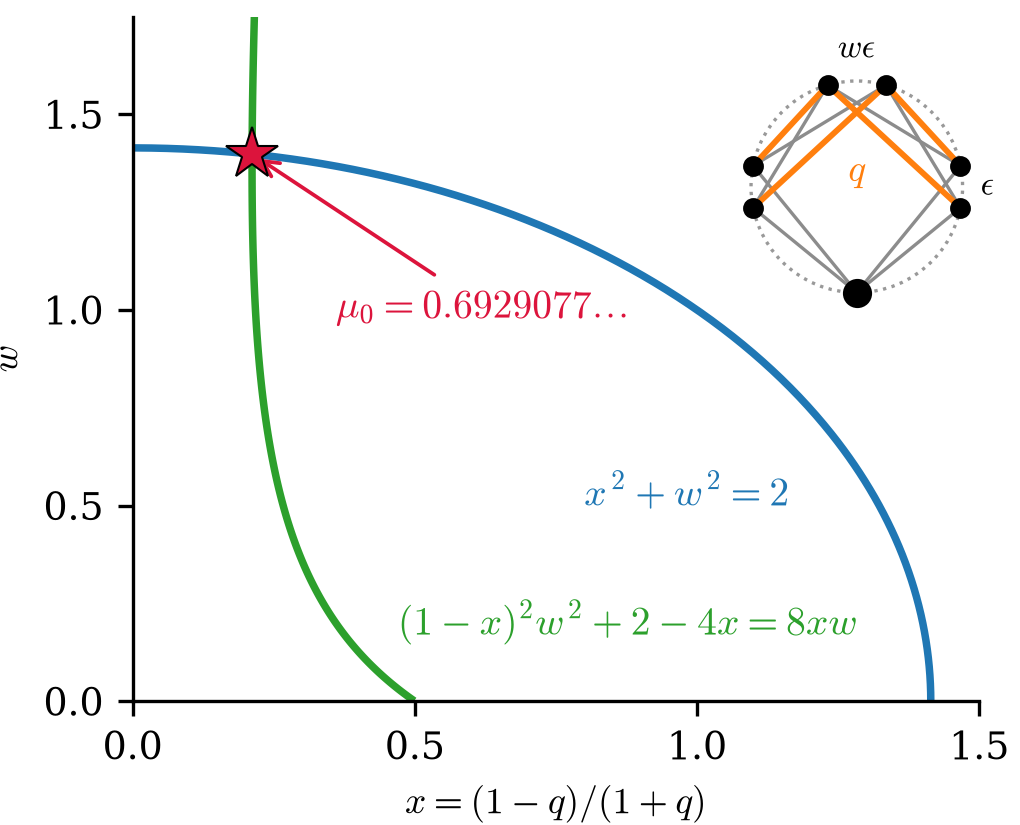}
\caption{Where $\mu_0$ comes from. Inset: a split state of Ref.~\onlinecite{OKeeffeLB}, with three
groups split by angles $\epsilon$, $w\epsilon$ and $\epsilon$ and the crossed links (orange) thinned to density $q$. It is
marginally stable when two of its modes are neutral: the circle $x^2+w^2=2$ and the green curve, with
$x=(1-q)/(1+q)$. They cross at $x_*=0.2117\ldots$, giving $\mu_0=(3+x_*)/(4+3x_*)$.}
\label{fig:circle}
\end{figure}

\section{Introduction}\label{sec:intro}

Taylor showed in 2012 that identical Kuramoto oscillators must synchronize when each one is coupled
to a large enough share of the others~\cite{Taylor2012}. Kassabov, Strogatz and Townsend later
conjectured that the smallest share that works is $3/4$~\cite{KST2021}. This paper finds the smallest
share exactly, and it is not $3/4$.

We use the setting of Refs.~\onlinecite{OKeeffeLB,OKeeffeUB}. Let $G$ be a simple graph on $n$ vertices
with adjacency matrix $A$. The phases obey
\begin{equation}
\dot\theta_j=\sum_{k=1}^{n}A_{jk}\sin(\theta_k-\theta_j),\qquad j=1,\dots,n,
\label{eq:kuramoto}
\end{equation}
which is the gradient flow of
\begin{equation}
V(\theta)=\sum_{j<k}A_{jk}\bigl[1-\cos(\theta_j-\theta_k)\bigr].
\label{eq:potential}
\end{equation}
A \emph{stable state} is a local minimum of $V$, as in Refs.~\onlinecite{OKeeffeLB,OKeeffeUB,LZ2026}.
With $\delta$ the minimum degree, the \emph{connectivity} of $G$ is $\mu=\delta/(n-1)$, and the critical
connectivity $\mu_c$ is the infimum of those $\mu$ for which every graph of connectivity at least $\mu$
has synchrony as its only stable state~\cite{Taylor2012,KST2021}. A graph is \emph{globally
synchronizing} if almost every initial condition converges to sync (the term is sometimes used for the
static property; here it is meant dynamically, as in Refs.~\onlinecite{KST2021,OKeeffeAG}). The
\emph{dynamical threshold} $\mu_g$ is the infimum of those $\mu$ for which every graph of connectivity at
least $\mu$ is globally synchronizing.

Table~\ref{tab:history} lists the bounds so far. The conjectured value $3/4$ is where a state of four
equal clusters, a quarter turn apart, becomes flat to second order; a cubic argument of Lepsveridze and
Zhang shows it is still a saddle there, so $\mu_c<3/4$~\cite{LZ2026}. Our earlier work narrowed the
window from both ends. Reference~\onlinecite{OKeeffeLB} built stable nonsynchronous states
(Fig.~\ref{fig:circle}, inset) with connectivity arbitrarily close to
\begin{equation}
\mu_0=\frac{4+2q_*}{7+q_*}=0.692907706369586363\ldots,
\label{eq:mu0}
\end{equation}
where $q_*=0.6505691669\ldots$ is the unique positive root of
\begin{multline}
9q^8+72q^7+288q^6+448q^5+470q^4\\
+88q^3-208q^2-128q-15=0
\label{eq:octic}
\end{multline}
Reference~\onlinecite{OKeeffeUB} proved $\mu_c\le0.717$, and Ref.~\onlinecite{OKeeffeAG} showed that at that connectivity almost every initial condition synchronizes, so $\mu_g\le0.717$. The gap between $0.6929$ and $0.717$ is
what remains, and the theorem below removes it.

\begin{theorem}[Main result]\label{thm:main}
Let $G$ be a finite simple graph on $n\ge2$ vertices with minimum degree $\delta\ge\mu_0(n-1)$, with
$\mu_0$ the algebraic number of Eq.~\eqref{eq:mu0}. Then
\begin{enumerate}
\item[(a)] every local minimum of the energy $V$ of Eq.~\eqref{eq:potential} on $G$ is synchronous: all
$\theta_j$ are equal modulo $2\pi$; and
\item[(b)] $G$ is globally synchronizing: for almost every initial condition $\theta(0)\in[0,2\pi)^n$, the solution of Eq.~\eqref{eq:kuramoto} synchronizes, $\theta_j(t)\to\theta_\infty$ for every $j$.
\end{enumerate}
Hence $\mu_c=\mu_g=\mu_0=0.6929077063695863\ldots$
\end{theorem}

The states of Ref.~\onlinecite{OKeeffeLB} are strict local minima at connectivities approaching $\mu_0$
from below, so $\mu_c\ge\mu_0$, and each attracts an open set, so $\mu_g\ge\mu_0$; parts (a) and (b) give the reverse inequalities ($\mu_c=\mu_0$ needs only part (a)).
Part (a) is proved with computer assistance: hand-proved reductions turn it into finitely many
inequalities, each checked in exact arithmetic (Secs.~\ref{sec:idea}--\ref{sec:verify}). Part (b) reuses
that proof: away from the \emph{square states}, whose phases all lie on the corners of one square, every piece of it uses only linear stability, so it applies to
every equilibrium with a positive semidefinite Hessian, and the square states themselves are handled by the analysis of
Ref.~\onlinecite{OKeeffeAG}, extended to groups that break into unlinked pieces (Sec.~\ref{sec:dyn}). Part (b) also rests on
\L{}ojasiewicz's gradient inequality~\cite{Lojasiewicz1963}.
An independent proof of both parts, also formalized in Lean~4, appears in Ref.~\onlinecite{Huang2026}.

Two features of the statement are forced, not chosen. First, \emph{stable} must mean a genuine local
minimum. A weaker, linear notion (zero torque and a positive semidefinite Hessian) fails: on the
eight-vertex graph built from four two-vertex cliques, each joined completely to its two neighbors in a
cycle, the state with clique $j$ at angle $j\pi/2$ passes every second-order test, at connectivity
$5/7>\mu_0$, yet is a saddle at third order (Appendix~\ref{app:zero}). Second, $\mu_0$ cannot be
replaced by any smaller number, such as the decimal $0.6929077$: by Ref.~\onlinecite{OKeeffeLB}, every
smaller connectivity is reached by graphs with stable nonsynchronous states.

The rest of the paper explains the proof without its arithmetic. Section~\ref{sec:setting} turns a
stable state into a finite weighted object and measures its distance $D_4$ from the square states.
Section~\ref{sec:idea} describes the four regions of the proof, Sec.~\ref{sec:sharp} why the proof stops exactly at $\mu_0$ and outlines the proof of part (b), and Sec.~\ref{sec:verify} how the computations were checked. The appendices state the hand-proved steps and outline their proofs.

\section{From graphs to macrostates}\label{sec:setting}

The proof never works with the graph directly. This section replaces a state on any graph by one finite
object, its macrostate, lists the conditions that stability imposes on it, and defines the distance $D_4$
that sorts macrostates into the four regions of Sec.~\ref{sec:idea}.

\begin{figure}[t]
\centering
\includegraphics[width=\columnwidth]{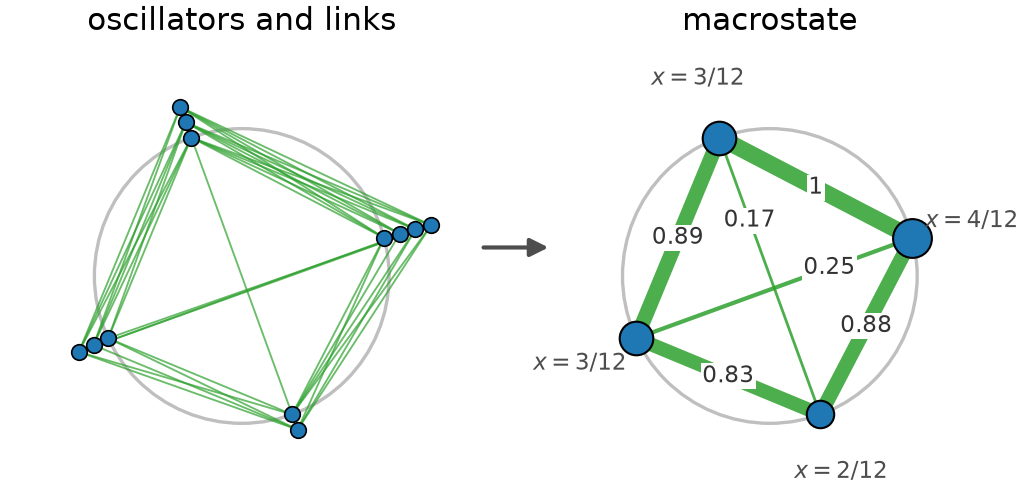}
\caption{From a state to its macrostate (schematic, adapted from Ref.~\onlinecite{OKeeffeUB}). Left: twelve
oscillators on the unit circle, with a chord for every edge; oscillators at the same phase
are stacked outward. Right: each stack becomes one cluster of mass $x_a$, and each bundle of chords
becomes one line labeled by its link density $P_{ab}$. Links inside a stack are not drawn.}
\label{fig:coarse}
\end{figure}

\paragraph*{Macrostates.} To picture a state, place each oscillator on the unit circle at its phase and
draw a chord for each edge. Oscillators tend to pile up at a few phases, joined by bundles of chords. A
macrostate keeps only that coarse picture: each pile becomes a cluster with a mass, the fraction of
oscillators in it, and each bundle becomes a link density, the fraction of possible links present
(Fig.~\ref{fig:coarse}). As in Ref.~\onlinecite{OKeeffeUB}, we describe a state by such a \emph{macrostate}
$T=(x,\varphi,P)$: finitely many clusters $a$ with masses $x_a\ge0$ summing to one, phases $\varphi_a$,
and symmetric link densities $P_{ab}=P_{ba}\in[0,1]$, the diagonal included. Its degrees, torques and
Hessian form are
\begin{align}
d_a&=\sum_bx_bP_{ab},\qquad
F_a=\sum_bx_bP_{ab}\sin(\varphi_b-\varphi_a),\label{eq:dF}\\
Q(f)&=\sum_{a,b}x_ax_bP_{ab}\cos(\varphi_a-\varphi_b)\,|f_a-f_b|^2,\label{eq:Q}
\end{align}
for complex vectors $f$. We call $T$ \emph{linearly stable at degree $\lambda$} if $d_a\ge\lambda$ and $F_a=0$ for every $a$, and $Q(f)\ge0$ for every $f$.
The condition $F_a=0$ says that the pulls on each cluster cancel; $Q\ge0$ says that no rigid motion of the
clusters lowers the energy to second order. Nothing here refers to the number of oscillators: only
fractions of oscillators and of links appear, so one argument about macrostates covers graphs of every
size, exactly and with no large-$n$ limit. The price is that a macrostate may have any number of
clusters, with masses as small as we like.

\paragraph*{The front end.} A stable state on a graph gives such a macrostate directly. Give every vertex
its own cluster, with mass $1/n$, its phase $\theta_v$, and links $P=A+I$: the graph's edges plus a link
from each vertex to itself. The self-links change neither the torque (since $\sin0=0$) nor $Q$ (since
$f_a-f_a=0$), but they add $1/n$ to every degree. So
\begin{equation}
d_v=\frac{\deg v+1}{n}\ \ge\ \frac{\delta+1}{n}\ \ge\ \mu_0+\frac{1-\mu_0}{n}\ >\ \mu_0
\label{eq:degree}
\end{equation}
whenever $\delta\ge\mu_0(n-1)$. At a local minimum the gradient of $V$ vanishes and its Hessian is
positive semidefinite (PSD), so $F_v=0$ and $Q\ge0$ ($Q(f)$ is $2/n^2$ times the Hessian form on
$\mathrm{Re}\,f$ plus the same on $\mathrm{Im}\,f$). The graph macrostate is therefore linearly stable at
degree $\mu_0$ (Appendix~\ref{app:front}). Testing $Q$ on the indicator of one vertex shows that the local
cosine field $\sum_bx_bP_{ab}\cos(\varphi_a-\varphi_b)$ is at least $1/n$. And since every degree exceeds
$(n-1)/2$, every connected component of $G$ has more than $n/2$ vertices, so $G$ is connected. Apart from
one step on the square states, which needs the graph and a genuine local minimum, nothing else about the
graph is used: every certificate below excludes linearly stable macrostates with arbitrary masses and
fractional links, so it applies to graphs in particular.

\begin{figure*}[t]
\centering
\includegraphics[width=0.86\textwidth]{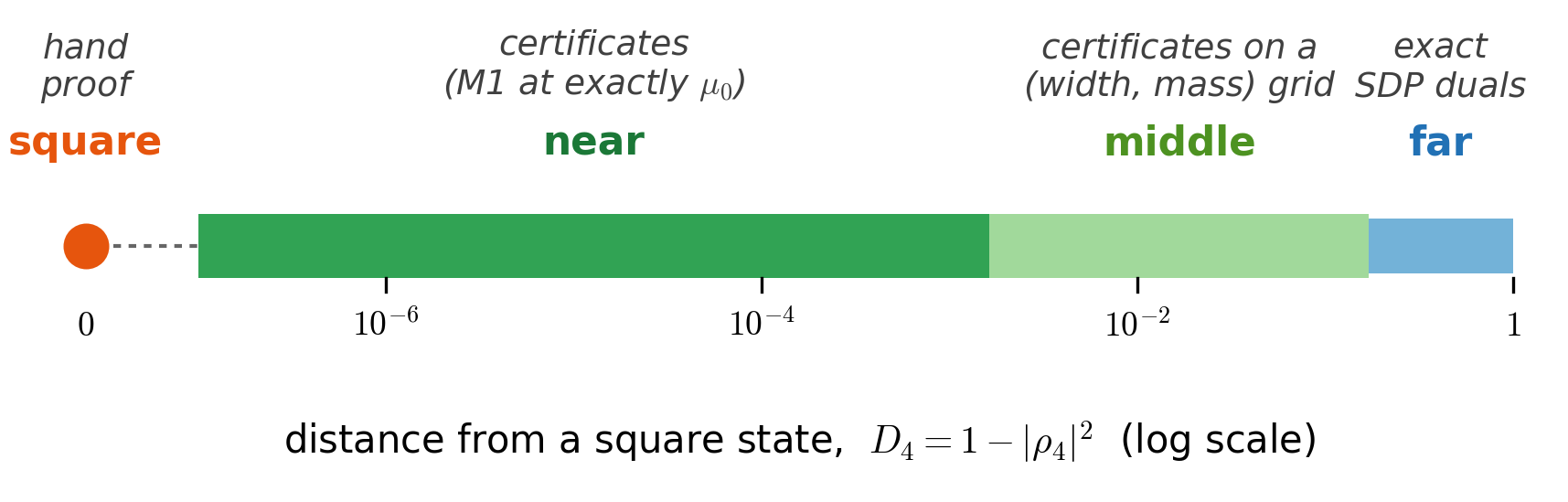}
\caption{The plan of the proof. A nonsynchronous local minimum gives a linearly stable macrostate (Appendix~\ref{app:front}) at some distance $D_4$ from a square state; square states ($D_4=0$) are excluded by hand, the near and middle regions by kernel certificates (Sec.~\ref{sec:idea}), and the far region by exact dual certificates of a moment relaxation (the SDP duals of the figure). The near region reaches every $D_4>0$; the log scale cannot show its left end. The middle and far regions overlap just above $D_4=0.17$ (Appendix~\ref{app:coverage}).}
\label{fig:arch}
\end{figure*}

\paragraph*{Why square states are dangerous.} Links between clusters a quarter turn apart carry weight
$\cos(\pi/2)=0$ in $Q$: they raise the degree at no cost in stability. Links half a turn apart
destabilize. So the states that come closest to beating sync have all their phases on the corners of one
square. The four-cluster state at degree $3/4$ is the extreme case: $Q$ vanishes identically, which is
why second-order arguments stall at $3/4$~\cite{KST2021}.

\paragraph*{Distance from the square states.} Write $\rho_k=\sum_ax_ae^{ik\varphi_a}$ for the $k$th order parameter. As in Ref.~\onlinecite{OKeeffeUB}, we measure the distance from the square states by the
\emph{fourth defect}
\begin{equation}
D_4=1-|\rho_4|^2=\sum_ax_a\bigl|e^{4i\varphi_a}-\rho_4\bigr|^2\in[0,1].
\label{eq:D4}
\end{equation}
It vanishes exactly when every $e^{4i\varphi_a}$ is the same, that is, when all phases lie on the corners
of one square: the \emph{square states}. They include sync and the four-cluster state of Ref.~\onlinecite{KST2021}. Multiplying every phase by four
sends the four corners of a square to a single point, so square states are those whose fourth harmonics
are synchronized, $|\rho_4|=1$. For phases within small offsets of the corners, $D_4$ is about $16$ times
the mass-weighted variance of the offsets.

\paragraph*{Groups, masses and width.} When $D_4>0$, rotate so that $\rho_4\ge0$ and assign each cluster
to a nearest corner $j\pi/2$, $j=0,1,2,3$, writing $\varphi_a=j\pi/2+t_a$ with $|t_a|\le\pi/4$. (At a tie
either corner may be chosen, once and for all.) The four \emph{groups} have masses $X_j$ summing to one. Rotating by quarter turns and reflecting,
we may take group $0$ to be a lightest group and write $X=(W,A,B,C)$ with $A\ge C$; a heaviest group,
of mass $M$, is then group $1$ ($M=A$, next to the lightest) or group $2$ ($M=B$, opposite it). The
spread of the clusters about their corners is measured by the \emph{width} $h\ge0$,
\begin{equation}
h^2=\sum_ax_a\sin^2t_a\cos^2t_a=\frac{1-|\rho_4|}{8},\ \ D_4=16h^2-64h^4 .
\label{eq:width}
\end{equation}
The map $h\mapsto D_4$ is strictly increasing on $0\le h^2\le1/8$, so $D_4=0$ exactly when $h=0$. The
certificates near the square states work in the rational half-angle chart $y=2\tan(t/2)$, in which
$\cos t$, $\sin t$, $p=\sin(4t)/4$ and $q=\sin^2t\cos^2t$ (not to be confused with the link density $q$ of Ref.~\onlinecite{OKeeffeLB}) are rational functions of $y$ with positive denominators, and $|y|\le2(\sqrt2-1)<0.829$ (Appendix~\ref{app:front}).

\section{The idea of the proof}\label{sec:idea}

Suppose a dense graph had a nonsynchronous stable state. Its macrostate is linearly stable at degree
$\mu_0$, and we show that no such macrostate exists, except on the square states, where the graph's local
minimum finishes the job. Figure~\ref{fig:arch} shows the plan. The $D_4$ axis is split into four pieces,
\begin{equation}
\begin{aligned}
&\text{square:}&&D_4=0;\\
&\text{near:}&&0<h\le0.0101\ \ (D_4\le0.0016314940134336);\\
&\text{middle:}&&0.0101\le h\le0.106\ \ (D_4\le0.171696147456);\\
&\text{far:}&&0.17\le D_4\le1.
\end{aligned}
\label{eq:pieces}
\end{equation}
All endpoints are exact, and each piece is closed at the ends it shares with its neighbors. The square piece is settled by hand; each of the others is excluded by \emph{certificates}, explicit multipliers that combine the conditions of linear stability into an inequality that fails throughout the piece, checked by computer in exact arithmetic (\emph{One inequality} below; Appendix~\ref{app:far}).

The pieces need different tools because the states look different in each. Far from the square states,
the phases are spread out and stability fails by a margin, so coarse information, averages of the phases
and links, is enough to see the contradiction. Near the square states, a state looks like four thin
groups at the corners, and the contradiction is delicate: it depends on the group masses and on how thin
the groups are. So there we track the masses and the width $h$ directly. The square states themselves are
invisible to second order and need the local minimum.

\paragraph*{On the square states.} As Sec.~\ref{sec:setting} explains, no second-order argument can exclude a square state with linked groups, so we go to third order, as Lepsveridze and Zhang did~\cite{LZ2026}. Equilibrium forces the same number $\Omega$ of links between each pair of adjacent groups, and a PSD Hessian forbids links between opposite groups.
Turning group $j$ by $jt$ then changes the energy by exactly $\Omega(3\sin t-\sin3t)=4\Omega\sin^3t$, which is
negative for small $t<0$. So a local minimum has $\Omega=0$, and since the graph is connected it is sync
(Lemma~\ref{lem:zero}). This is the only place where the proof uses more than linear stability; every
other piece also excludes PSD equilibria.

\paragraph*{The near region.} Near the square states the dangerous macrostates are those whose group
masses sit near
\begin{equation}
X_*=(1-3a_*,a_*,a_*,a_*),\ \ a_*=\frac{2}{7+q_*}=0.26141846\ldots,
\label{eq:Xstar}
\end{equation}
the collapsed limit of the extremal states of Ref.~\onlinecite{OKeeffeLB} (Fig.~\ref{fig:states}). Here the best stable nonsynchronous states live, and there is no slack: this is where most of the work goes (Sec.~\ref{sec:sharp}). The
near piece is covered by two certificates, for every width $0<h\le0.0101$. One, M1, covers masses within
$0.0061$ (in each of $A$, $B$, $C$) of $X_*$, and is the only piece computed at the algebraic degree
$\mu_0$ and the algebraic point $X_*$ themselves (Appendix~\ref{app:near}). The other, E3, covers all
masses at least $0.006$ from a rational point $X_r=(1-3a_r,a_r,a_r,a_r)$ with $|a_r-a_*|<10^{-15}$. Their mass domains overlap.

\paragraph*{The middle region.} For $0.0101\le h\le0.106$ the macrostates are sorted by the heaviest mass
$M$ (Table~\ref{tab:chain}). A hand-proved lemma (WIDTH, Appendix~\ref{app:width}) shows that every group
is lighter than $0.34$ whenever $0<h\le0.106$. Below that ceiling, ten certificates tile the plane of
width and heaviest mass: certificates on the low side exclude nearly equal groups ($M$ from $1/4$ up to about
$0.2614$--$0.2627$), certificates around $X_*$ exclude the masses near it, and certificates on the heavy
side exclude the rest. Each certificate excludes a closed rectangle of $(h,M)$, for each orientation (heaviest group next to
or opposite the lightest) and for every macrostate with masses in it, whatever its angles and links.

\paragraph*{The far region.} For $D_4\ge0.17$ the group picture is not needed. Here we use a Fourier
moment relaxation, as in Ref.~\onlinecite{OKeeffeUB}: equilibrium, stability and degree become linear
equations, linear inequalities and PSD matrix conditions on rotation-averaged moments of the phases and
links. On each band of $D_4$ an exact dual certificate (nonnegative weights on the inequalities, PSD
weights on the matrix conditions) combines them into a contradiction. The band $[0.17,1]$ is covered by
17 closed segments and 92 boxes of moment coordinates. Seven boxes are empty by a covariance inequality;
each of the other 85 has its own certificate (Appendix~\ref{app:far}).

\paragraph*{One inequality.} All near and middle certificates rest on one inequality. The idea is
to sum one well-chosen function over every link: stability makes the sum large, while the links' being at
most $1$ makes it small. Choose, for each cluster $a$, a number $\beta_a\ge0$ (a ``degree price''), a real number $\tau_a$ (a
``torque multiplier'') and a real vector $v_a$ (a Hessian test vector), and define the pair kernel
\begin{equation}
\begin{aligned}
K_{ab}={}&\beta_a+\beta_b+(\tau_a-\tau_b)\sin(\varphi_b-\varphi_a)\\
&+\|v_a-v_b\|^2\cos(\varphi_b-\varphi_a).
\end{aligned}
\label{eq:kernel}
\end{equation}
Summing against the links, $\sum_{a,b}x_ax_bP_{ab}K_{ab}$ equals twice the degree-weighted mass of
$\beta$, plus a torque term that vanishes at equilibrium, plus $Q$ evaluated on each coordinate of $v$.
So at a linearly stable macrostate of degree at least $\lambda$,
\begin{equation}
\sum_{a,b}x_ax_bP_{ab}K_{ab}\ \ge\ 2\lambda\sum_ax_a\beta_a .
\label{eq:common}
\end{equation}
The links are unknown, but they lie in $[0,1]$. If a function $R$ satisfies $R\ge0$ and $R\ge K$ for every
pair of angles, then $P_{ab}K_{ab}\le R_{ab}$ whatever the sign of $K_{ab}$, and
\begin{equation}
2\lambda\sum_ax_a\beta_a\ \le\ \sum_{a,b}x_ax_bR_{ab}.
\label{eq:majorant}
\end{equation}
The right side no longer involves the links. A certificate chooses $\beta$, $\tau$, $v$ as polynomials in
the chart coordinate $y$ on each group, and $R$ as a sum of products of single-cluster functions minus a
PSD quadratic, so that $\sum x_ax_bR_{ab}$ depends only on the group masses, on $\sum_ax_ap_a=0$ and on
$\sum_ax_aq_a=h^2$, up to a negative square. Inequality~\eqref{eq:majorant} then says that the mean of a
known function $g(y;X,h^2)$ over the clusters is at most zero, and the certificate proves that $g$ is
strictly positive wherever a cluster can sit, a contradiction. In words: a certificate is a recipe that trades the unknown links for a bound that depends only on the group masses and the width; where that bound is impossible, no stable state can live.

Three devices make this work on whole regions instead of single points. The pointwise inequalities
$R\ge0$ and $R\ge K$, and the positivity of $g$, are polynomial inequalities on boxes, proved by expanding
in the Bernstein basis~\cite{Farouki2012}, whose coefficients bound the polynomial, and subdividing until
every coefficient has the right sign. The masses enter affinely or concavely, so it suffices to check
pairs of vertices of a mass polytope (polarization); and the width enters affinely through $h^2$, so the
two ends of a width interval suffice. Finally, a few hand-proved inequalities bound the link mass between
opposite groups and the loss on links between adjacent groups; certificates may add these to the
majorant. Appendix~\ref{app:kernel} states all of this precisely.

\paragraph*{How the pieces fit.} A proof by cases is only as strong as its cover, so the exact endpoints in Eq.~\eqref{eq:pieces} and the rectangles of Table~\ref{tab:chain} were checked by a coverage program and again in a separate audit. The coverage programs check
every ordering of the four masses and every choice of lightest group, reflection and heaviest group, and
cover every width slab from $M=1/4$ to the WIDTH ceiling; the program of the first version of this paper
also rejects ten deliberately broken covers, one with a gap of $10^{-25}$ (Appendix~\ref{app:coverage}).

\section{Why $\mu_0$ is the true threshold}\label{sec:sharp}

\begin{figure}[t]
\centering
\includegraphics[width=\columnwidth]{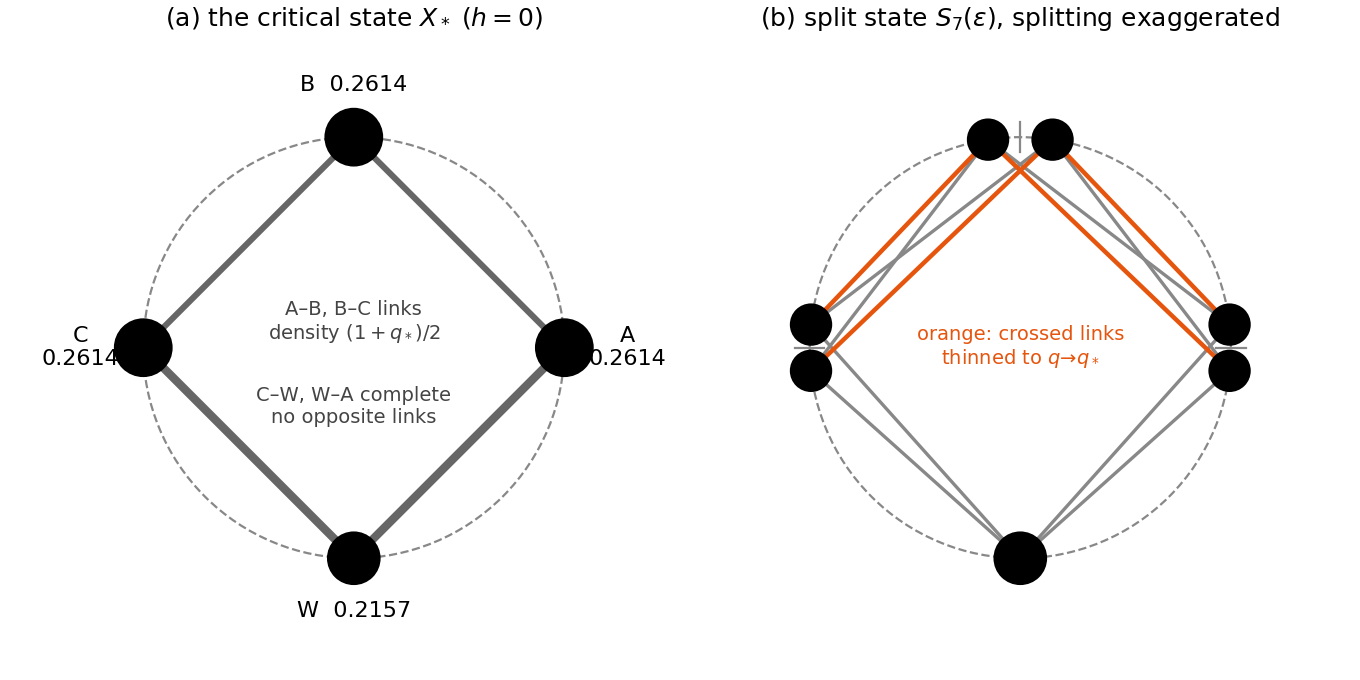}
\caption{The extremal states (dot area proportional to mass). (a) The critical state $X_*$: groups at the
quarter turns with masses $0.2614$ (A, B, C) and $0.2157$ (W), no links between opposite groups, and links
A--B and B--C at density $(1+q_*)/2$; its degree is exactly $\mu_0$ and its Hessian is PSD. (b) The split
state $S_7(\epsilon)$ of Ref.~\onlinecite{OKeeffeLB}: A, B and C each split in two at angles of order
$\epsilon$, with the crossed links (orange) thinned to density $q<q_*$. These states are strictly stable,
and their degree tends to $\mu_0$ as $q\to q_*$ and $\epsilon\to0$.}
\label{fig:states}
\end{figure}

Why does the proof stop exactly at $\mu_0$? Because of the split states $S_7$ of
Ref.~\onlinecite{OKeeffeLB} (Figs.~\ref{fig:circle} and~\ref{fig:states}). Start from the four-cluster state,
split three neighboring clusters into two halves, and pull the halves apart by angles of order $\epsilon$.
Thin the four ``crossed'' links between neighboring halves to a density $q$. Each half has mass $1/(7+q)$, and the connectivity of the limiting link pattern is
$(4+2q)/(7+q)$. Requiring two modes to be exactly neutral (the crossing in Fig.~\ref{fig:circle}) fixes $q=q_*$, the root of
Eq.~\eqref{eq:octic}; backing $q$ off by a small $t>0$ makes the state strictly stable for small enough
$\epsilon$. As $t,\epsilon\to0$ the degree tends to $\mu_0$ from below~\cite{OKeeffeLB}.

As $\epsilon\to0$ the two halves of each split cluster merge, and $S_7$ collapses onto a square state with
group masses $X_*$ of Eq.~\eqref{eq:Xstar}: three groups of mass $2/(7+q_*)$ and one of mass
$1-6/(7+q_*)$. So the hardest macrostates for an upper bound sit at small width and at masses near $X_*$.
This has three consequences for the proof.

\paragraph*{Near $X_*$, no degree floor below $\mu_0$ works.} Suppose a certificate uses only zero
torque, a PSD Hessian and a degree floor $m<\mu_0$, as all of ours except M1 do. For $q<q_*$ close to $q_*$ and small
enough splitting, the states $S_7$ of Ref.~\onlinecite{OKeeffeLB} are strictly stable, hence linearly
stable, with degree between $m$ and $\mu_0$, positive width as small as we like, and group masses as close
to $X_*$ as we like. So such a certificate cannot exclude any set $\{0<h<\eta,\ \|X-X_*\|<\eta\}$, and
neither can any finite family of them. Our pieces respect this. E3 and the
middle kernels work at the rational floor $m=0.6929077063695863$, which lies below $\mu_0$ by about
$6.4\times10^{-17}$ (and the far bands at $0.6929$). Accordingly, M1, which covers the masses next to $X_*$
at every width $0<h\le0.0101$, works at the algebraic degree $\mu_0$ and the algebraic point $X_*$ themselves.
There the contradiction comes from higher-order terms in the offsets (Appendix~\ref{app:near}).

\paragraph*{Why $\mu_0$ and not a decimal.} The certificates use only normalized degree $(\delta+1)/n\ge\mu_0$, which the hypothesis of Theorem~\ref{thm:main} provides; the extra slack $(1-\mu_0)/n$ in Eq.~\eqref{eq:degree} is never needed. A hypothesis written with the decimal $0.6929077$ would not suffice: there are circulant graphs of large even order with $\delta\ge0.6929077(n-1)$ whose normalized degree is below $m$ (Appendix~\ref{app:front}), and the certificates say nothing about them.

\paragraph*{The square state itself needs third order.} The critical state $X_*$ is itself a linearly
stable square state at degree exactly $\mu_0$, so no second-order argument can exclude it; on graphs, only
the cubic descent of Lemma~\ref{lem:zero} does. This is why Theorem~\ref{thm:main}(a) needs genuine local
minima (the eight-vertex example of Sec.~\ref{sec:intro}).

In short, the lower bound of Ref.~\onlinecite{OKeeffeLB} and the upper bound here meet at one state,
$X_*$, from two sides. The stable states $S_7$ approach it from just below $\mu_0$, with widths shrinking to
zero; the proof excludes everything at degree $\mu_0$ and above, including $X_*$ itself, which falls only at
third order.

\input{corollary}

\section{Verification and trust base}\label{sec:verify}

The proof has two kinds of steps. \emph{Hand-proved} steps are ordinary mathematical arguments; the appendices state them and outline their proofs, and the full arguments are available from the author on request. \emph{Certified} steps are finite computations in exact arithmetic, checked by
short programs: rational arithmetic (Python's \texttt{fractions}, GMP rationals via \texttt{gmpy2}, and
FLINT integer and rational matrices via \texttt{python-flint}), plus, for the two repaired kernels of
M1, Arb ball arithmetic with outward rounding (also via \texttt{python-flint}), used only to bound
quantities away from zero and never to certify an identity. No floating-point number, eigenvalue routine or optimizer decides any
acceptance. Optimizers (CVXOPT, Clarabel) only proposed the certificates.

\paragraph*{What is proved by hand.}
\begin{itemize}
\item The front end: self-links, degree, torque, the Hessian form, connectivity, groups and the chart
(Appendix~\ref{app:front}).
\item The square-state lemma (Appendix~\ref{app:zero}).
\item The inequality~\eqref{eq:majorant} and its variants: signed and homogeneous prices, bounds on links between groups, polarization over mass polytopes (Appendix~\ref{app:kernel}).
\item The mass bounds of WIDTH, and the mass projection and moment estimate by which M1 reaches every
positive width (Appendix~\ref{app:near}).
\item Validity of every row family of the far relaxation, the one-direction Hessian inequality that gives
its second-moment caps, the covariance exclusion of seven boxes, and the box-cover lemma
(Appendix~\ref{app:far}).
\end{itemize}

\paragraph*{What is checked by computer.}
\begin{itemize}
\item The 12 near and middle certificates (M1, E3 and the 10 of Table~\ref{tab:chain}): in the middle
region 44,252,016 sign checks, of which 31,675,696 suffice (Appendix~\ref{app:kernel}). The certificates
kept from the first version of this paper are replayed by one checker of about 2,500 lines of Python; the
parts that are new here (two repaired kernels of M1, the extension of H38 and one changed cell of H106) are
checked by separate exact programs (Appendices~\ref{app:kernel} and~\ref{app:near}).
\item The far region: on the route of Fig.~\ref{fig:arch}, 85 terminal dual certificates and 69 certified
cap projections (the route inherits all 23 original cap chains and keeps their three projections of $R_1$)
(Appendix~\ref{app:far}).
\item The composition: exact endpoints, all orientations and orderings, and the tilings
(Appendix~\ref{app:coverage}).
\item The bracket $0.692907706369586363<\mu_0<0.692907706369586364$, and the comparison of every
rational degree floor with $\mu_0$.
\end{itemize}

\paragraph*{Earlier routes.} The certificates above form the shortest audited route, not the original one.
The first version of this paper used 15 near and middle certificates (with U1 at the smallest widths), 92 far dual certificates and 138 projections. The original route used 18 near and middle certificates and 185 far boxes in 23
bands. All three routes were audited. On the highest middle slab, $0.075\le h\le0.106$, there are two independently built certificates, U106 and M6. Every piece on every route was checked independently of the program that produced
it, by replay from frozen copies, by reimplementation, or both; Appendix~\ref{app:checks} lists the checks
piece by piece (Table~\ref{tab:audits}).

\paragraph*{What must be trusted.} Beyond the hand proofs, a reader must trust the exact-arithmetic
libraries named above, the Python interpreter running the checkers (which refuse to run with assertions
disabled), and the integrity of the frozen data, which is pinned by SHA-256 digests. Hashes identify the
data; they do not replace any deduction.

\paragraph*{Formal proof.} Our three earlier papers~\cite{OKeeffeLB,OKeeffeUB,OKeeffeAG} are formalized in Lean~4 with
Mathlib~\cite{mathlib}: the lower bound $\mu_c\ge\mu_0$, the upper bound $\mu_c\le0.717$, and almost-global
synchrony at $0.717$ (the latter with \L{}ojasiewicz's gradient inequality~\cite{Lojasiewicz1963} as an
explicit hypothesis). For the present paper, three parts of the formalization follow the text closely. (i) The statement: a Lean theorem
whose conclusion is exactly Theorem~\ref{thm:main}(a), with Mathlib's \texttt{IsLocalMin}, the algebraic $\mu_0$ of Ref.~\onlinecite{OKeeffeLB}, and synchrony modulo $2\pi$; and the consequence $\mu_c=\mu_0$. (ii) The front end: from a
nonsynchronous local minimum to a finite macrostate with degree above $\mu_0$, zero torque, PSD Hessian,
ordered groups, the exact width identity~\eqref{eq:width} and the chart; and the square-state lemma, which
uses the local minimum. (iii) Kernel soundness: inequalities~\eqref{eq:common}--\eqref{eq:majorant} and
the polarization lemma. \ifx\leanfinal\leanfinalTRUE
Beyond these, the complete proof of Theorem~\ref{thm:main}, parts (a) and (b), is formalized in Lean~4 and checked by
the Lean kernel, using only the three standard axioms of Lean's logic; as in our earlier papers, part (b)
takes \L{}ojasiewicz's inequality as an explicit hypothesis (Appendix~\ref{app:dyn}). An independent
audit confirmed that the statement matches Theorem~\ref{thm:main}(a) and (b). The formal proof follows the
decomposition of the first version of this paper; the simplified computer steps of the present version
are checked by the ancillary programs.
\else
The main Lean theorem is assembled with the three region exclusions as hypotheses. The near-region exclusion is proved in Lean, and so are all but a few pieces of the middle and far regions; the remaining pieces are being compiled. Only the three standard axioms of Lean's
logic are used, and an independent audit confirmed that the statement matches Theorem~\ref{thm:main}(a).
For Theorem~\ref{thm:main}(b), the square-state step is already a Lean theorem, at every normalized degree
above $11/16$ and with no convergence hypothesis; the rest of part (b) is formal once the region
exclusions are proved for flat equilibria, with \L{}ojasiewicz's inequality as an explicit hypothesis
(Appendix~\ref{app:dyn}).

The formalization follows the certificates of the two earlier routes (see \emph{Earlier routes} above),
whichever was ready first. The formal proof therefore follows the decomposition of the first version of
this paper; the simplified computer steps of the present version are checked by the ancillary programs.
At the time of writing, the near exclusion, most of the middle exclusion and
the far exclusion for $D_4\ge0.3$ are formalized; the remaining middle certificates (L50, L75 and M6) and
the rest of the far exclusion are being compiled from the same certificates. We intend to report the
unconditional Lean theorem, its axiom audit and the build instructions in a revised version.
\fi

\section{Discussion}\label{sec:discussion}

\paragraph*{The threshold.} Dense Kuramoto networks have an exact critical connectivity, $\mu_c=\mu_g=\mu_0$,
an algebraic number of degree eight. The split four-cluster states of Ref.~\onlinecite{OKeeffeLB} approach this
threshold, and above it no network has a stable nonsynchronous state.

\paragraph*{Linear stability almost suffices.} Every piece of the proof away from the square states uses only zero
torque, a PSD Hessian and the degree. So at connectivity $\mu_0$ and above, every nonsynchronous equilibrium
whose Hessian is PSD is a square state. Only on the square states does the genuine local minimum matter,
and there the cubic descent of Lemma~\ref{lem:zero} is enough. This is what makes Theorem~\ref{thm:main}(b) possible.

\paragraph*{Dynamics.} The static and dynamical thresholds coincide (Theorem~\ref{thm:main}(b)). What
makes this work is that the cubics at flat square states never have a local minimum of positive value on
the sphere of directions; such a minimum would trap a whole cone, and with it a positive volume.

\paragraph*{The proof.} The proof is long and computer-assisted, with 12 kernel certificates and 85 far certificates. Much of this length comes from the absence of slack near $X_*$
(Sec.~\ref{sec:sharp}). M1 treats the limit $h\to0$ at $X_*$ directly; a proof without computer certificates remains open.
Ref.~\onlinecite{OKeeffeUB} suggested that after rescaling this limit is a finite-dimensional semidefinite
problem. We have not pursued that here. Other thresholds of the same kind, for nonidentical oscillators or with frustration, may yield to the same combination of hand-proved reductions and exact
certificates.

\section*{Methods}\label{sec:methods}
\subsection*{Use of AI tools}

AI agents, Claude Opus and Claude Fable (Anthropic) and GPT-6.1 Sol, GPT-6.2 Astra and GPT-6.3 Astra
(OpenAI Codex), directed by the author, did much of this work: they developed the certificate
families, wrote the generators and checkers, found the certificates, wrote the Lean formalization of the
statement and front end, audited one another's work, and drafted the manuscript. Every component was audited adversarially in separate AI sessions (these are the independent checks of Table~\ref{tab:audits}), and
every certificate is checked in exact arithmetic by programs available upon request. The author chose the problem, set
the standard of evidence, decided which results to trust, and edited the text, and takes full
responsibility for the content.

\section*{Data availability}
The exact checkers for the near and middle regions (of this version and of the first version), the far
cap and terminal checkers of this version, the coverage programs and the SHA-256 manifests of all frozen
certificates are included as ancillary files with this preprint. The Lean~4 proof of Theorem~\ref{thm:main},
with build instructions and the programs that generated its certificate modules, is available at
\url{https://github.com/Khev/kuramoto-mu0-lean}. The generated Lean modules and the frozen near, middle and
far certificates are archived at Zenodo, \url{https://doi.org/10.5281/zenodo.25394202}; the 85 far terminal certificates
in the packed format of Appendix~\ref{app:far} (97,500,787 bytes) are rebuilt from these data by the ancillary program
\texttt{far.py}.

\section*{Author Declarations}
\subsection*{Conflict of Interest}
The author has no conflicts to disclose.

\appendix

\begin{table*}[t]
\caption{The middle region on the shortest route: one sufficient chain of closed mass intervals for each
closed width slab. ``to'' gives the upper end of a low-side certificate, starting from $M=1/4$; paired numbers
are for the heaviest group next to / opposite the lightest. Heavy-side certificates run from the end of the
central interval past the WIDTH ceiling $0.34$: H38 covers $M\in[0.27,0.30/0.29]$ for $0<h\le0.038$;
CAPS covers the slabs $[0.290,0.294]/[0.2805,0.282]$ on $h\in[0.038,0.058]$,
$[0.294,0.30]/[0.282,0.29]$ on $[0.038,0.075]$ and $[0.299,0.30]/[0.285,0.29]$ on $[0.075,0.106]$; H106
covers $[0.30,0.37]/[0.29,0.37]$ for $0<h\le0.106$.}
\label{tab:chain}
\small
\begin{ruledtabular}
\begin{tabular}{llll}
width $h$ & low side & central & heavy side\\
\hline
$[0.0101,0.031]$ & W5 to $\ge0.26142$ & L31 $[0.260,0.270]$ & H38, H106\\
$[0.031,0.038]$ & W5 to $0.26145$ & L38 $[0.26142,0.270]$ & H38, H106\\
$[0.038,0.050]$ & W5 to $\ge0.26145$ & L50 $[0.26142,\,0.290/0.2805]$ & CAPS, H106\\
$[0.050,0.075]$ & W14 to $0.26189$ & L75 $[0.26189,\,0.294/0.282]$ & CAPS, H106\\
$[0.075,0.106]$ & W14 to $0.26267$ & U106 $[0.26267,\,0.299/0.285]$ & CAPS, H106\\
\end{tabular}
\end{ruledtabular}
\end{table*}

\section{The front end}\label{app:front}

\begin{lemma}[Graph to macrostate]\label{lem:lift}
Let $\theta$ be a local minimum of $V$ on a finite simple graph $G$ with $n\ge2$ vertices and
$\delta\ge\mu_0(n-1)$. Give vertex $v$ mass $1/n$, phase $\theta_v$ and links $P=A+I$. This macrostate has
$d_v=(\deg v+1)/n\ge\mu_0+(1-\mu_0)/n$, $F_v=0$ and $Q(f)\ge0$ for every complex $f$; its local cosine
field is at least $1/n$; and $G$ is connected.
\end{lemma}

\begin{proof}
Write $\Delta_{vw}=\theta_w-\theta_v$. A local minimum modulo common rotation lifts to a local minimum of
$V$, since adding a constant to all phases makes no difference. Differentiating $V(\theta+sf)$ at $s=0$
for real $f$ gives first derivative $-\sum_vf_v\sum_wA_{vw}\sin\Delta_{vw}=0$, so the torque vanishes at
every vertex, and second derivative $\sum_{v<w}A_{vw}\cos\Delta_{vw}(f_v-f_w)^2\ge0$. No strict minimum or
spectral gap is needed. The diagonal of $P$ adds $1/n$ to each degree and nothing to the torque or to $Q$.
For complex $f$, $Q(f)$ is $2/n^2$ times the Hessian form on $\mathrm{Re}\,f$ plus the same on
$\mathrm{Im}\,f$. Testing on the indicator of vertex $v$ gives
$\sum_wP_{vw}\cos\Delta_{vw}/n-1/n=H_{vv}/n\ge0$. Finally,
$(\delta+1)/n\ge\mu_0+(1-\mu_0)/n$ follows from $\delta\ge\mu_0(n-1)$, and it exceeds $1/2$, so every
connected component has more than $n/2$ vertices.
\end{proof}

\paragraph*{Conventions.} Draws in all double sums are independent and with replacement: a pair sum includes $a=b$, with weight
$x_a^2$. Every test vector may be any function of the vertex, including discontinuous indicators and
functions of the chart. If one prefers a macrostate indexed by distinct phases, one may merge vertices with
equal phase and average $P$ over each product of merged classes; degrees and torques become class averages
and $Q$ is the original form restricted to class-constant tests.

\paragraph*{Degree floors.} The certificates use two rational floors below $\mu_0$,
\begin{equation}
\tfrac12<u=0.6929<m=0.6929077063695863<\mu_0,
\end{equation}
and M1 also uses $\mu_0$ itself. The inequalities follow from the sign of the octic at
$(7\lambda-4)/(2-\lambda)$, the inverse of the increasing map $q\mapsto(4+2q)/(7+q)$, for each rational
$\lambda$. The far bands, WIDTH and the heavy-side mass planes use $u$; all other near and middle kernels
use $m$. Equation~\eqref{eq:degree} exceeds all of them.

\paragraph*{The literal decimal.} For large even $n$, take $k=\lceil0.6929077(n-1)\rceil$, join each
vertex of a cycle to all vertices within cyclic distance $\lfloor k/2\rfloor$, and add the antipodal
matching if $k$ is odd. Then $\delta=k\ge0.6929077(n-1)$, but $(k+1)/n\le0.6929077+(2-0.6929077)/n<m$ once
$n$ is large. A Lean theorem checks the arithmetic of this example ($n=10^9$, $k=692907700$).

\paragraph*{Groups and width.} If $\rho_4\ne0$, rotate by $\arg(\rho_4)/4$; then
$\sum_ax_ap_a=0$ and $\sum_ax_aq_a=h^2=(1-|\rho_4|)/8$ with $p=\sin(4t)/4$ and
$q=(1-\cos4t)/8=\sin^2t\cos^2t$, and $D_4=1-|\rho_4|^2=16h^2-64h^4$. The difference
$D_4(z)-D_4(z')=16(z-z')(1-4z-4z')$ shows that $D_4$ is strictly increasing in $z=h^2\in[0,1/8]$. Quarter-turn rotations and reflections $j\mapsto sj+b$, $t\mapsto st$ ($s=\pm1$) transport the
chosen group labels together with the links; torque changes sign with $s$ and the cosine is unchanged. The
increasing weak orders of $(W,A,B,C)$ that remain after these choices are $0312$, $0321$ and $0231$, and
weak inequalities cover all ties, including the uniform vector.

\paragraph*{The chart.} With $y=2\tan(t/2)$, $c=1-y^2/4$ and $D=1+y^2/4$,
\begin{equation}
(\cos t,\sin t)=\frac{(c,y)}{D},\quad p=\frac{cy(c^2-y^2)}{D^4},\quad q=\frac{c^2y^2}{D^4},
\end{equation}
and $|t|\le\pi/4$ gives $|y|\le2(\sqrt2-1)<0.829$. Certificates are proved on $|y|\le0.829$, slightly wider than needed, so both ends of each quarter are included.

\section{The square states}\label{app:zero}

\begin{lemma}[Zero defect; after Lepsveridze and Zhang~\cite{LZ2026}]\label{lem:zero}
Let $G$ have $(\delta+1)/n>1/2$, and let $\theta$ be a local minimum of $V$ whose phases all lie on the
corners of one square. Then $\theta$ is synchronous.
\end{lemma}

\begin{proof}
Let $B_j=\{v:\theta_v=\theta_*+j\pi/2\}$, $j=0,1,2,3$, some possibly empty. Test the Hessian on $f=\mathbf1_{B_0\cup B_1}$: edges inside a group and edges between adjacent groups contribute $0$ (zero
difference, or $\cos(\pi/2)=0$), and every edge between opposite groups contributes $\cos\pi=-1$. Writing $e(S,T)$ for the number of edges between $S$ and $T$, the Hessian form is $-[e(B_0,B_2)+e(B_1,B_3)]$; since it is nonnegative, there are no opposite edges. Let $\Omega_j=e(B_j,B_{j+1})$,
indices modulo $4$. Summing the torque over $v\in B_j$, forward neighbors contribute $\sin(\pi/2)=1$,
backward neighbors $-1$ and others $0$, so $\Omega_j-\Omega_{j-1}=0$. Hence all four adjacent cuts equal one number
$\Omega\ge0$, and an empty group forces $\Omega=0$.

Every component of $G$ has at least $\delta+1>n/2$ vertices, so $G$ is connected. If $\Omega=0$ every edge
joins equal phases, so connectivity forces synchrony. If $\Omega>0$, shift every phase in $B_j$ by $jt$. Three
of the cyclic adjacent differences become $\pi/2+t$ and the fourth becomes $\pi/2-3t$ modulo $2\pi$, and
energies inside groups are unchanged. Exactly,
\begin{equation}
V(t)-V(0)=\Omega(3\sin t-\sin3t)=4\Omega\sin^3t,
\end{equation}
which is negative for small $t<0$. Subtracting the mean shift makes no difference, so this is also a
descent modulo rotation, contradicting local minimality.
\end{proof}

\paragraph*{A linearly stable saddle above the threshold.} Let $G$ be the lexicographic product of the
four-cycle with $K_2$: four groups $B_0,\dots,B_3$ of two vertices, an edge inside each group, all four
edges between cyclically adjacent groups, none between opposite ones. Then $n=8$, every degree is $5$, and
$\delta/(n-1)=5/7>\mu_0$. At $\theta_v=j\pi/2$ for $v\in B_j$ every vertex has two neighbors a quarter turn
ahead and two behind, so the torque vanishes. The Hessian is block diagonal with four copies of
$\bigl(\begin{smallmatrix}1&-1\\-1&1\end{smallmatrix}\bigr)$, hence PSD. Yet $\Omega=4$, and the shift above
changes the energy by $16\sin^3t<0$ for $t<0$; at $t=-2\arctan(1/100)$ the change is exactly
$-128000000/1000300030001$. So Theorem~\ref{thm:main}(a) is false if ``stable'' means only zero torque and a
PSD Hessian. A Lean theorem records this example.

\section{Near and middle certificates}\label{app:kernel}

Throughout, $T$ is a linearly stable macrostate at degree at least $\lambda$, and all double sums are over
ordered pairs, including $a=b$.

\begin{lemma}[Kernel inequality]\label{lem:kernel}
Let $\beta_a\ge0$, $\tau_a\in\R$, $v_a\in\R^k$, and let $K$ be as in Eq.~\eqref{eq:kernel}. Let $J_{ab}=J_{ba}$
be any real ``charge'', and let $R_{ab}$ satisfy $R_{ab}\ge0$ and $R_{ab}\ge K_{ab}+J_{ab}$ for all $a,b$. Then
\begin{equation}
2\lambda\sum_ax_a\beta_a+\sum_{a,b}x_ax_bP_{ab}J_{ab}\ \le\ \sum_{a,b}x_ax_bR_{ab}.
\label{eq:lemkernel}
\end{equation}
\end{lemma}

\begin{proof}
By symmetry of $P$, $\sum x_ax_bP_{ab}(\beta_a+\beta_b)=2\sum_ax_a\beta_ad_a\ge2\lambda\sum x_a\beta_a$. By
antisymmetry of the sine, the torque term equals $2\sum_ax_a\tau_aF_a=0$. The vector term is $\sum_kQ(v^{(k)})\ge0$.
This proves Eq.~\eqref{eq:common}. Since $0\le P_{ab}\le1$, $P_{ab}w\le\max(0,w)\le R_{ab}$ for
$w=K_{ab}+J_{ab}$ of either sign. Sum against $x_ax_b$.
\end{proof}

The positive part matters: one cannot drop $P$ against a signed expression. Gram factors are allowed: a
term $(v_a-v_b)^{\mathsf T}G(v_a-v_b)\cos$ with $G\succeq0$ is a sum of squares through a square root of $G$.
Explicit rational fields may be added to fitted ones with any weight $\gamma\ge0$ (concatenating
$v\oplus\sqrt\gamma\,v'$), as long as the total $\beta$ stays nonnegative; the positive part is taken after
the sum.

\paragraph*{Signed rows.} Let $I_j$ be the indicator of group $j$ and
$\Phi=(I_0,I_2,I_1-I_3,p,q)$, whose mean is $U=(W,B,A-C,0,h^2)$. For nominal values $U_0,h_0$ (which need not
equal the true ones) take
\begin{equation}
\begin{aligned}
R_{ab}={}&\lambda\beta_a-Z_a-e_a(q_a+h_0^2)+\ell_a\cdot(\Phi_b-U_0)\\
&+(a\leftrightarrow b)-w_a\cdot w_b ,
\end{aligned}
\end{equation}
where $Z_a$, $e_a$ and the vector $\ell_a$ are functions of the cluster's group and chart coordinate, and
$(a\leftrightarrow b)$ repeats the preceding terms with $a$ and $b$ exchanged. Then Lemma~\ref{lem:kernel}
with $J=0$ gives $\sum_ax_ag_a\le-\tfrac12\|\sum_ax_aw_a\|^2\le0$ with $g=Z+e(q+h_0^2)-\ell\cdot(U-U_0)$. The zero-mean functions
$I_j-X_j$, $p$ and $q-h^2$ may be added to $g$ with either sign.

\paragraph*{Homogeneous rows.} With $\beta=y^2b_0$, $\tau=-y+y^2t_0$ and
$R_{ab}=y_a^2[L\cdot I_b+D_f(q_b-h_0^2)]+y_aZp_b+(a\leftrightarrow b)-w_a^{\mathsf T}Sw_b$, $S\succeq0$, the price
$g=y^2[\lambda b_0-L\cdot X+D_f(h_0^2-h^2)]$ has $\sum x_ag_a\le-\frac12\sum x_ax_bP_{ab}J_{ab}$, with no sign
condition on $D_f$. A pointwise strict sign of $g/y^2$ suffices when $h>0$, since then $y\ne0$ on positive
mass.

\paragraph*{Charges on links between groups.} Count each cut between adjacent groups once. Let $L_i$ be its link mass, $T_i$ the
same weighted by $\cos(t_b-t_a)$, $O$ the link mass between opposite groups, and $O_i$ the part of it
touching group $i$. Summing torque over one group cancels its internal terms and gives
$|T_i-T_{i-1}|\le O_i$. With the heaviest group $j$ and $\Gamma=M(\lambda-M)-2WC$,
\begin{equation}
\Gamma\le2O+(L_{j-1}-T_{j-1})+(L_j-T_j),
\end{equation}
for any links. Charges $J=\omega+2d$ on opposite pairs and $d(1-\cos(t_b-t_a))$ on the two cuts incident to
$j$ then give $\sum x_ag_a\le-\omega O-d\max(0,\Gamma)$, and a certificate may add $d\,r\,\Gamma_\tau$ for any
$r\ge0$ with mean at most one, where $\Gamma_\tau=\Gamma-(C-W-\tau)^2/2$ (for a rational tilt $\tau$) is
concave in $X$. Different certificate families use $r=1$, $r=q/H^2$, or $r=y^2\psi(y)/H^2$ with a certified minorant $0\le y^2\psi\le q$, where $H$ is the upper end of the certificate's width interval (so the mean $h^2/H^2$ is at most one). H38
and H106 may multiply the last choice by $\nu(1-s)+s$, with $s=h^2/H^2$, $H$ now the upper end of the width
interval or subinterval on which the price is checked, and a rational $0\le\nu\le2$: the multiplier is
nonnegative, the mean of $r$ times it stays at most $s(2-s)\le1$, and the price stays affine in $h^2$, so
these certificates reach every positive width with no lower width bound. Another variant bounds the two incident losses together by
$\tfrac12(1-X_{j+2})\sum_ax_ay_a^2$, the sum running over the three groups other than $j+2$.

\paragraph*{Polarization.} Suppose that at each vertex $V_i$ of a mass polytope a certificate gives a valid
price $G_i(y;X,z)$ (nonnegative combinations plus zero-mean identities) that is concave in $X$ and affine in
$z=h^2$. If the true masses are $X=\sum_i\alpha_iV_i$ with convex weights, then
\begin{equation}
\begin{aligned}
&\sum_i\alpha_iG_i(y;X,z)\\
&\quad\ge\tfrac12\sum_{i,k}\alpha_i\alpha_k\bigl[G_i(y;V_k,z)+G_k(y;V_i,z)\bigr].
\end{aligned}
\end{equation}
So strict positivity of every two-vertex bracket, including $i=k$, at both ends of the width interval,
contradicts the nonpositive mean. In a full-dimensional cell fewer brackets suffice: cone the cell from
one vertex over a fan triangulation of each facet not containing that vertex, and write $X$ in one tetrahedron that contains it;
only pairs of vertices that share a tetrahedron are then needed. For $M\le b$ with $1/4<b\le1/3$ the capped simplex is the hull of the
cyclic rotations of $(1-3b,b,b,b)$; for shells with $M>1/4$ the direction $(X-\mathbf1/4)/(M-1/4)$ lies in an
explicit triangle in each weak order. Polytope splits keep both closed halves.

\paragraph*{Bernstein checks.} A polynomial on a box is rewritten in the tensor Bernstein basis, whose
functions are nonnegative and sum to one, so nonnegative coefficients prove nonnegativity; de Casteljau
subdivision at midpoints gives the coefficients on both closed halves. At a corner where the constant and
linear terms vanish (the origin of the chart), the checker divides by $r^2$ on two triangles after verifying
the vanishing exactly. All scaling is by common positive factors.

\paragraph*{One checker.} All near and middle certificates of the first version of this paper, and the
original route's certificates, are replayed by a single exact checker of 2,465 Python lines (206 of them a common
algebraic core), which decodes the fields, rebuilds both pointwise inequalities from the same decoded
data, clips mass polytopes in integer homogeneous coordinates, and checks every polarization. Its verdicts
and counts agree with the original checkers on all certificates. The parts that are new here (two repaired
kernels of M1, the extension of H38 and one changed cell of H106) are checked by separate exact programs that
reuse its decoder, and again by an independent audit with its own programs. The ten middle certificates
make 896 references to base kernels, of which 448 are distinct.

\section{The near region and WIDTH}\label{app:near}\label{app:width}

\paragraph*{WIDTH.} Let $T$ be nonsynchronous and linearly stable at degree $u=0.6929$ with $0<h\le0.106$.
Then $0.1<X_j<0.34$ for every group, every adjacent cut has cosine-weighted link mass $T_i>0.04$, and if
$h\le0.0101$ then $X_j>0.149$. The proof has four steps.
(i) $|\rho_1|\le1-u$. The local field $\sum_bx_bP_{ab}e^{i\varphi_b}$ differs from $\rho_1$ by at most
$1-d_a\le1-u$, and by zero torque and the nonnegative cosine field it is a nonnegative multiple of
$e^{i\varphi_a}$. So if $|\rho_1|>1-u$ all phases lie in an open half circle, and then zero torque at the
largest phase, and connectivity, force all phases to be equal.
(ii) A tangent-torque test ($\beta=0$, $\tau=-\tan t$, $v$ the group's corner direction over $\sqrt2$) in
Lemma~\ref{lem:kernel} gives $2O\le B(M)=(2.829M+4H)H^2$ for $h\le H$. (iii) The same test with $v$
concentrated on the diameter through the heaviest group, with values $\pm1$ at its two ends and $0$
elsewhere, bounds the opposite mass $Y$ by $2.75\,Y(M+u-1)\le B(M)+4H^4$; at $H=0.106$ this gives $Y<0.18$
whenever $M\ge0.34$. (iv) The degree condition on the heaviest group $j$ gives $M(u-M)\le L_{j-1}+L_j+O_j$. The adjacent losses $E_j=(L_{j-1}-T_{j-1})+(L_j-T_j)$ on the two cuts at $j$ satisfy $E_j\le2.8MH^2$ ($2.70MH^2$ at $H=0.0101$), and chaining the one-group torque bounds $|T_i-T_{i-1}|\le O_i$ around the cycle of groups gives $T_{j-1}+T_j\le2T_k+2O-O_j$ for every cut $k$. Hence
$2T_k\ge f(M)=M(u-M)-B(M)-2.8MH^2$. For $0.34\le M\le0.50$ the two cuts at the opposite group carry at
most $Y(1-M-Y)<0.18(0.82-M)$, which is below $f(M)$ by concavity, checked at the two ends. For $M\ge0.50$
the projection of $\rho_1$ on the heaviest axis exceeds $1-u$, contradicting (i). For $M\le0.34$, $f$
bounds every cut, and hence every mass, from below. The constants are exact rationals. (The first version
of this paper proved a longer form, up to $D_4=0.192$, that no step of the present route uses.)

\paragraph*{M1: the central cube.} Let $s=\max_{j\in\{A,B,C\}}|X_j-a_*|$. M1 excludes $s\le0.0061$ for
every $0<h\le0.0101$, at the algebraic degree $\mu_0=2-5a_*$.
Unlike the other kernels it keeps a square in Lemma~\ref{lem:kernel}: its majorant contains
$2Q_{ij}p_ap_b+2U_jp_b+2U_ip_a-2U_a^{\mathsf T}C^{-1}U_b$ with $C=2\mathbf1\mathbf1^{\mathsf T}-Q\succeq2I$,
whose mean is minus a completed square $G$. Of its 15 kernels, two have leading terms built
from $q_*$ so that, at $X_*$ and degree $\mu_0$, the majorant has zero constant and linear terms in the
chart and its quadratic part dominates the kernel's (with equality on the AB and BC cuts), and the constant
term of the price vanishes on A, B and C. These cancellations are polynomial identities in $q_*$, verified exactly modulo the octic~\eqref{eq:octic}
through inverses checked by a B\'ezout identity, so no irreducibility is assumed; the remaining signs of
the two kernels are checked with outward-rounded enclosures.
A mass estimate, made before any kernel is chosen, moves the true masses to
$X'=X+(3,-1,-1,-1)b_*$ inside a six-plane polytope, with $0.23h^2\le b_*\le0.33S+1.65O$, where
$S=\sum_ax_ay_a^2$ and $O$ is the opposite link mass. Nine tetrahedra tile
the polytope (checked by 36 separating planes and an exact volume), and 10,920 polarized sign checks on 13 cells
give an integrated lower bound at $X'$. All but two brackets were checked at the rational floor $m$ and the
rational center $X_r$ of E3 with a reserve of $10^{-7}$, which absorbs the move to $\mu_0$ and $X_*$ and the
repair of the two kernels. The other two, of the vertex $X_*$ with itself on the lowest width band
$0<h\le0.006$ (168 of the 10,920 checks), use mixtures of the two repaired kernels only, and their price, divided by $y^2$, is at least $0.0155|y|$, with no width floor. A final moment estimate
returns from $X'$ to $X$: its cost, in $S-h^2$, $O$ and $G$, is paid by the opposite payment, the square and
the cubic and quartic moments of $|y|$, since $\sum_ax_a|y_a|^3\ge hS$. So the contradiction holds at every
positive width.

\paragraph*{E3: away from the center.} Let $a_r=2/(7+0.650569166944799)$, a rational within $10^{-15}$
of $a_*$, and $X_r=(1-3a_r,a_r,a_r,a_r)$. E3 excludes $\max_{j\in\{A,B,C\}}|X_j-a_r|\ge0.006$ for
$0<h\le0.0101$ with the lightest group
labeled $W$. It uses the mass bounds above, lower planes on the masses derived from the cut inequality and
AM--GM, and 22 signed kernels with 8,288 sign checks.

\section{The far relaxation}\label{app:far}

\paragraph*{Variables.} For a macrostate write $z_a=e^{i\varphi_a}$ and $n_{pq}=\sum_{a,b}x_ax_bP_{ab}z_a^pz_b^q$.
Average over a uniform rotation and an independent fair reflection, taking all products first, and define
\begin{equation}
\begin{aligned}
\mathcal X(k_1,\dots,k_t)&=\E\Bigl[\prod_i\rho_{k_i}\Bigr],\\
N(p,q;k_1,\dots,k_t)&=\E\Bigl[n_{pq}\prod_i\rho_{k_i}\Bigr].
\end{aligned}
\end{equation}
Then $R_k=|\rho_k|^2=\mathcal X(-k,k)$ and $D_4=1-R_4$. The average imposes no symmetry on the macrostate itself.

\paragraph*{Rows.} Each row is a necessary condition for a single linearly stable macrostate at degree $u$:
\begin{itemize}
\item torque identities $N(k+1,-1;L)=N(k-1,1;L)$, from multiplying $F_a=0$ by $z_a^k\rho_L$;
\item phase Grams and Toeplitz determinants (Gram matrices of powers of $z$ and of products of order
parameters), edge and complement capacity Grams ($\sum x_ax_bP_{ab}g\bar g'$ and the same with $1-P$),
marked Hessian Grams ($Q$ on combinations of $z_a^k\rho_r$), and degree Grams with weight $d_a-u\ge0$;
\item conditional blocks on an extra sampled cluster, fourth-defect Grams weighted by
$P_{01}(1-\cos4(\varphi_0-\varphi_1))$ or its complement, and covariance caps
$|\rho_{j+4}-\rho_j\rho_4|\le\sqrt{(1-R_j)D_4}$;
\item products of nonnegative scalars that hold for one macrostate but not for mixtures: for a coordinate in
a window $[\ell,h]$, $(R-\ell)(h-R)\ge0$ and the products of $R-\ell$ or $h-R$ with $R_j$, $1-R_j$ and the
nonnegative edge quantities.
\end{itemize}
These are the row families of Ref.~\onlinecite{OKeeffeUB} (Appendices B--C) and extensions of them built the same way, whose validity proofs are available on request. A
relaxation may contain pseudo-moment vectors that come from no macrostate; excluding the larger set is
enough.

\paragraph*{Caps on $R_1$ and $R_2$.} Let $\eta=1-u$. By step (i) of WIDTH (Appendix~\ref{app:width}),
$R_1\le\eta^2$. Rotate so that $\rho_2\ge0$ and test the Hessian on the real vector $f_a=\cos\varphi_a$.
Zero torque gives $\sum_bx_bP_{ab}f_b=f_a\sum_bx_bP_{ab}\cos(\varphi_b-\varphi_a)$, so
\begin{equation*}
0\le\tfrac12Q(f)=\sum_{a,b}x_ax_bP_{ab}f_af_b\bigl[1-\cos(\varphi_a-\varphi_b)\bigr].
\end{equation*}
With every $P_{ab}=1$ the right side would be $(\sum_ax_af_a)^2-|\sum_ax_af_ae^{i\varphi_a}|^2\le R_1-A^2$,
where $A=\sum_ax_af_a^2=(1+\sqrt{R_2})/2$; the missing links remove at most $2\eta A$, since
$|f_af_b(1-\cos)|\le f_a^2+f_b^2$ and every missing degree $1-d_a$ is at most $\eta$. Hence
$A^2-2\eta A\le R_1$, that is,
\begin{equation}
R_2\le\bigl(2\eta+2\sqrt{\eta^2+R_1}-1\bigr)^2 .
\label{eq:R2cap}
\end{equation}
At $u=6929/10000$ it gives $R_2<0.234$ for $R_1\le\eta^2$, and $R_2<0.070$ for $R_1\le0.01$. These imply
the order inequality $2R_1+A_0R_2\le B_0$ of Ref.~\onlinecite{OKeeffeUB}, with $A_0=2-12\eta^2$ and
$B_0=16\eta^2-1$, and its squared form, which the relaxations use as starting rows; with step (i) they also
give the original starting caps
\begin{equation}
R_1\le\frac{9431041}{10^8},\qquad R_2\le\frac{12724164}{21706877}.
\end{equation}
Equation~\eqref{eq:R2cap} holds for a single macrostate, not for mixtures of pseudo-moments, so it is used
between projections, not inside a relaxation.

\paragraph*{Certificates.} On a box of coordinates, a certificate is a set of nonnegative weights on the
scalar inequalities, weights of either sign on the equations, and PSD matrices (integer outer products,
so no eigenvalue tolerance is involved) on the matrix conditions, whose combination is an affine function
$b_0+\sum_kr_kv_k$ of coordinates scaled to $[-1,1]$. The box is excluded when $b_0+\sum_k|r_k|<0$, computed
exactly. Each band first tightens the cap on $R_1$ by three chained projections, each certified the
same way and each followed by Eq.~\eqref{eq:R2cap} for the new cap on $R_2$; any upper bound at least the
certified one is a valid new cap. (The first version of this paper certified three further projections of
$R_2$ per band; in all 23 bands Eq.~\eqref{eq:R2cap} gives a smaller cap than each of them.) The terminal
certificates store their Gram factors rounded to dyadic rationals and packed in binary; each decoded
certificate is contracted again in exact arithmetic, and the test above passes on all of them.

\paragraph*{Seven empty boxes.} If $R_{|k-4|}\le x$ and $D_4\le d$ with $x+d<1$, the covariance cap with
$j=k-4$ and $|\rho_4|^2=1-D_4$ give
\begin{equation*}
|\rho_k|\le\sqrt{x(1-d)}+\sqrt{(1-x)d},
\end{equation*}
whose right side increases in $x$ and $d$ (write $x=\sin^2\alpha$, $d=\sin^2\beta$). Evaluated at the upper
ends of a box's windows, its square lies below the lower end of the box's window for $R_k$ in seven boxes:
for $k=3$, one box in each of the six lowest bands, and for $k=7$, one more box in $[0.192,0.215]$. These
boxes stay in the tilings with this proof in place of a certificate.

\paragraph*{Box covers.} Closed boxes inside a full-dimensional root box, with pairwise disjoint interiors
and total volume equal to the root's, cover the root including its boundary: a missed point would have a
relatively open neighborhood of positive volume outside the finite closed union. All far tilings are checked
this way, in exact arithmetic.

\paragraph*{The two far covers.} The original cover has 23 closed bands with knots $0.17$, $0.192$, $0.215$,
$0.24$, $0.268$, $0.30$, $0.336$, $0.368$, $0.40$, $0.448$, $0.50$, $0.56$, $0.60$, $0.672$, $0.70$, $0.784$,
$0.80$, $0.896$, $0.90$, $0.93$, $0.96$, $0.99$, $0.999$, $1$, with 185 terminal boxes and 138 projections; its
terminal payload is about $1.4$~GB. The shortest route keeps the six original bands on $[0.17,0.336]$ (56
boxes) and replaces the rest by eleven other segments with 36 boxes: $[42/125,46/125]$ (5),
$[46/125,2/5]$ (7), $[2/5,56/125]$ (7), $[56/125,1/2]$ (7), $[1/2,3/5]$ (1), $[3/5,7/10]$ (1),
$[7/10,4/5]$ (1), $[4/5,9/10]$ (1), $[9/10,93/100]$ (1), $[93/100,24/25]$ (4) and $[24/25,1]$ (1). Several of
these segments are a single box, so one certificate excludes the whole segment. Seven of the 56 boxes are
the empty boxes above, so 85 boxes carry certificates. Their terminal certificates take 97,500,787 bytes
in the packed format, against 799,173,150 bytes for the same 85 in the format of the first version. On the three lowest bands
the whole-band relaxation has an exact feasible pseudo-moment point (checked by its author, not separately
audited), so with these rows those bands must be subdivided.

\section{Coverage and joins}\label{app:coverage}

\paragraph*{Proof of Theorem~\ref{thm:main}(a).} By Lemma~\ref{lem:lift}, a nonsynchronous local minimum gives a
macrostate that is linearly stable at degree $>\mu_0$. If $D_4=0$, Lemma~\ref{lem:zero} applies.
Otherwise $h>0$, and one of the following excludes it: M1 or E3 ($0<h\le0.0101$, with
$s\le0.0061$ or $\max_j|X_j-a_r|\ge0.006$); WIDTH together with the chain of
Table~\ref{tab:chain} ($0.0101\le h\le0.106$); or the far cover ($D_4\ge0.17$). The rest of this appendix
shows that these regions cover every $h>0$. \hfill$\square$

\paragraph*{Width seams.} Exact values of $D_4=16h^2-64h^4$:

\begin{center}
\small
\begin{tabular}{ll}
\hline\hline
$h$ & $D_4$\\
\hline
$0.0101$ & $0.0016314940134336$\\
$0.031$ & $0.015316894656$\\
$0.038$ & $0.022970551296$\\
$0.050$ & $0.0396$\\
$0.075$ & $0.087975$\\
$0.106$ & $0.171696147456$\\
\hline\hline
\end{tabular}
\end{center}

\noindent The middle region therefore ends at $D_4=0.171696147456$ and overlaps the far start $0.17$ by
$0.001696147456$. (The rounded value $0.1717$ would overstate this endpoint and is not used.)

\paragraph*{Small widths.} For every $0<h\le0.0101$, M1 covers $s\le0.0061$ and E3 covers
$\max_j|X_j-a_r|\ge0.006$. Since $|a_*-a_r|<10^{-15}$, every mass vector with $s>0.0061$ has
$\max_j|X_j-a_r|>0.006$, so together they cover every mass. Every positive-defect state has $h>0$, and every
zero-defect state goes to Lemma~\ref{lem:zero}.

\paragraph*{The middle chain.} Table~\ref{tab:chain} lists one sufficient chain for each closed width slab.
The low side reaches at least the start of the central interval, the central interval reaches the start of
the heavy side, and the heavy side reaches past $0.34$; WIDTH excludes heavier groups for $h\le0.106$. Where two numbers are given, the first is for the heaviest group next to the lightest,
the second for the heaviest group opposite it.

\paragraph*{Counting.} On the original inventory, 18 exact test points have pairwise disjoint sets of
possible covering certificates, so that route needs at least 18 near and middle certificates. With W14
available, 15 such points exist, and the first version of this paper used 15. These counts assume the
original certificate domains. The present route extends M1, H38 and H106 to smaller widths and uses 12; we
claim no minimality for it. Every far band has an
interior stretch that no other piece covers.

\paragraph*{What the composition checks.} The coverage programs check the exact endpoints, all 75 weak
orders of the four masses and all 160 choices of lightest group, reflection and heaviest group, the
orientation of every certificate, both closed sides of every split, every singleton boundary, and the far
tilings and cap chains. They take each certificate's conclusion as input; the certificates themselves are checked by
the replays of Sec.~\ref{sec:verify}.

\def\DynAppendixPart{}\input{corollary}

\section{Independent checks}\label{app:checks}

\begin{table}[h]
\caption{Independent checks. ``Replay'' means rerunning a certificate's exact checks; ``reimplementation''
means a checker written without importing the original. The original route is the 18-certificate,
185-box route; the route of the first version of this paper has 15 near and middle certificates and 92 far
boxes; the shortest route is the 12-certificate route of Fig.~\ref{fig:arch} and Table~\ref{tab:chain},
with 85 far certificates.}
\label{tab:audits}
\small
\begin{ruledtabular}
\begin{tabular}{ll}
 \parbox[t]{0.27\columnwidth}{\raggedright piece} & \parbox[t]{0.66\columnwidth}{\raggedright independent checks} \\
 \hline
\parbox[t]{0.27\columnwidth}{\raggedright Front end} & \parbox[t]{0.66\columnwidth}{\raggedright two written audits; the second was written before reading the first, and they agree. The statement and front end are also proved in Lean (Sec.~\ref{sec:verify}).} \\
 \parbox[t]{0.27\columnwidth}{\raggedright Square states ($D_4=0$)} & \parbox[t]{0.66\columnwidth}{\raggedright several written proofs, an adversarial re-reading at $\mu_0$, and an existing Lean proof.} \\
 \parbox[t]{0.27\columnwidth}{\raggedright Near (U1, M1, E3)} & \parbox[t]{0.66\columnwidth}{\raggedright two independent audits with replays. The exact interval U1 checker was audited separately and agrees with the original cell by cell. Repaired M1 and E3: one reimplementation.} \\
 \parbox[t]{0.27\columnwidth}{\raggedright WIDTH} & \parbox[t]{0.66\columnwidth}{\raggedright three: two audits and an independent re-derivation with exact polynomial signs. Short form: one audit.} \\
 \parbox[t]{0.27\columnwidth}{\raggedright Middle certificates} & \parbox[t]{0.66\columnwidth}{\raggedright each certificate of the original route replayed twice from frozen copies, in two separate audits, and reimplemented in one new checker whose verdicts and counts match. W14, new on the shortest route, was replayed by the author of the coverage program and in a separate audit, which also reviewed the new checker and recomputed W14's polytopes independently. Extended H38 and H106: one reimplementation.} \\
 \parbox[t]{0.27\columnwidth}{\raggedright Far rows} & \parbox[t]{0.66\columnwidth}{\raggedright validity proved in three written audits; all $716{,}668$ scalar rows and $140{,}768$ Gram matrices of the original records rebuilt from formulas.} \\
 \parbox[t]{0.27\columnwidth}{\raggedright Far contractions, original route} & \parbox[t]{0.66\columnwidth}{\raggedright every band recontracted by two independent exact implementations.} \\
 \parbox[t]{0.27\columnwidth}{\raggedright Far contractions, 92-box route} & \parbox[t]{0.66\columnwidth}{\raggedright author's replay plus one separate reimplementation, which also recontracted all 138 cap projections. Packed certificates, Eq.~\eqref{eq:R2cap} and the seven empty boxes: one reimplementation.} \\
 \parbox[t]{0.27\columnwidth}{\raggedright Coverage and joins} & \parbox[t]{0.66\columnwidth}{\raggedright two independent programs, plus a separate replay; far join checked a third time; joins of this version checked again in one audit.} \\

\end{tabular}
\end{ruledtabular}
\end{table}

\clearpage
\section*{Note added}
While this manuscript was being prepared, the author learned of an independent proof that $\mu_c=\mu_g=\mu_0$, formalized in Lean~\cite{Huang2026}.

\bibliography{main}

\end{document}

%% file: corollary.tex
\ifdefined\DynAppendixPart
\section{Proof of Theorem~\ref{thm:main}(b)}\label{app:dyn}

Write $\widehat\mu=(\delta+1)/n$ for the normalized degree of Eq.~\eqref{eq:degree} (the augmented degree of Ref.~\onlinecite{OKeeffeAG}). The hypothesis
$\delta\ge\mu_0(n-1)$ gives $\widehat\mu\ge\mu_0+(1-\mu_0)/n$, but the proof uses only $\widehat\mu\ge\mu_0$;
since $\mu_0$ is irrational, this is the same as $\widehat\mu>\mu_0$. Note that $\mu_0>11/16>2/3$. As in
Ref.~\onlinecite{OKeeffeAG}, we work on the torus $\mathcal T$ of phases modulo common rotation, and a set
is \emph{null} if it has zero volume. An equilibrium is \emph{flat} if its Hessian is PSD.

\paragraph*{The lower bound.} The states of Ref.~\onlinecite{OKeeffeLB} are strictly stable (positive
definite Hessian modulo rotation) at connectivities arbitrarily close to $\mu_0$ from below, and each attracts an
open set. So $\mu_g\ge\mu_0$, and part (b) gives $\mu_g\le\mu_0$.

\paragraph*{Endpoints.} Appendix~A of Ref.~\onlinecite{OKeeffeAG} does not use the degree. (i) Every
trajectory converges to a single equilibrium, by \L{}ojasiewicz's gradient inequality for the analytic
energy~$V$~\cite{Lojasiewicz1963}. (ii) The trajectories that converge to equilibria with a negative
Hessian eigenvalue form a null set; the argument covers these equilibria by countably many balls and never
assumes that they are isolated. Every other nonsynchronous endpoint is flat. Parts 1--3 show that flat
nonsynchronous equilibria attract a null set.

\paragraph*{Part 1: flat equilibria are square states.} Let $\theta$ be a flat nonsynchronous equilibrium.
The proof of Lemma~\ref{lem:lift} uses the local minimum only through $\nabla V=0$ and a PSD Hessian, so
the macrostate of $\theta$ is linearly stable at degree $\widehat\mu\ge\mu_0$. Every certificate of the
near, middle and far regions excludes linearly stable macrostates with $D_4>0$ (Sec.~\ref{sec:setting}).
Its hypotheses are zero torque, $Q(f)\ge0$ on complex tests, and a degree floor no larger than $\mu_0$
that enters only as a lower bound (Appendix~\ref{app:front}). We re-read every certificate away from the square states
and the front end for this purpose and found no other hypothesis. Hence $D_4(\theta)=0$. The exclusion is
pointwise: it assumes neither isolated nor nondegenerate equilibria. So every nonsynchronous equilibrium
with $D_4>0$ has a negative Hessian eigenvalue, including those that form continua near a square state,
and (ii) covers it.

\paragraph*{Part 2: flat square states and their pieces.} Let $\theta$ be flat, nonsynchronous and square,
with groups $B_j$. Steps~1 and 2 of
Appendix~B of Ref.~\onlinecite{OKeeffeAG} use only $\widehat\mu>1/2$ (compare Lemma~\ref{lem:zero}). So there are no
links between opposite groups, and all four adjacent cuts equal one number $\Omega>0$. Step~3 there, which
makes each group internally connected, needs $\widehat\mu>0.7$. Below $0.7$ we call every connected
component of every $G[B_j]$ a \emph{piece}, and we need no bound on their number.

Pieces do occur. Let $n=10t$; make $B_0$ two disjoint $t$-cliques, $B_1$ and $B_3$
$3t$-cliques and $B_2$ a $2t$-clique; and join adjacent groups completely. Then every torque vanishes,
the Hessian is PSD with five zero eigenvalues, and $\widehat\mu=7/10$; at $t=5$, $\delta/(n-1)=34/49>\mu_0$.
So the $0.7$ of Ref.~\onlinecite{OKeeffeAG} is sharp for connected groups. At the square state, adjacent
links carry $\cos(\pi/2)=0$ and opposite links are absent, so the Hessian is the direct sum of the
Laplacians of the pieces. Its kernel is spanned by the piece indicators, and on their orthogonal
complement it is at least some $\kappa>0$. With $p$ pieces, there are $p-1$ neutral directions modulo
rotation.

\paragraph*{The exact cubic.} Turn each piece $P$ rigidly by $s_P$. Edges inside pieces are unchanged.
Orient every other edge from the piece behind to the piece a quarter turn ahead, and let $m_{PP'}$ count
the edges from $P$ to $P'$. A piece has neighbors outside itself only in the two adjacent groups, so
summing the torque over $P$ shows that as many edges enter $P$ as leave it, and since $G$ is connected
(as in the proof of Lemma~\ref{lem:zero}) so is the multigraph of pieces. As $1-\cos(\pi/2+\delta)=1+\sin\delta$,
exactly,
\begin{equation}
V-V_*=\sum_{P\to P'}m_{PP'}\sin(s_{P'}-s_P),
\label{eq:rigid}
\end{equation}
with $V_*$ the energy of the square state. The linear term vanishes by the balance, so
$V-V_*=\mathcal C(s)+O(|s|^5)$ with the cubic form
\begin{equation*}
\mathcal C(s)=-\tfrac16\sum_{P\to P'}m_{PP'}(s_{P'}-s_P)^3 .
\end{equation*}
Its Hessian is $\nabla^2\mathcal C(s)=-\sum m_{PP'}(s_{P'}-s_P)\,d_{PP'}d_{PP'}^{\mathsf T}$ with
$d_{PP'}=e_{P'}-e_P$. Since $|d_{PP'}|^2=2$, its trace in the coordinates $s_P$ is
$-2\sum m_{PP'}(s_{P'}-s_P)$, which is zero by the balance. If $s$ is not constant, some edge joins pieces
with $s_{P'}\ne s_P$, by connectivity, and the entry of $\nabla^2\mathcal C(s)$ at $(P,P')$ is
$m_{PP'}(s_{P'}-s_P)\ne0$: no edge runs the other way, since $P'$ lies a quarter turn ahead of $P$. A
nonzero symmetric matrix with zero trace is indefinite. Constants lie in its kernel, so
$\nabla^2\mathcal C(x)$ is indefinite at every $x\ne0$ modulo rotation, in any linear coordinates.

\paragraph*{Part 3: square-state basins are null.} Appendices~C--F of Ref.~\onlinecite{OKeeffeAG} carry
over with three changes, and Steps~2 and 3 of its Appendix~D are replaced.

\emph{Center manifold (its Appendix~C).} Write a displacement as $Jx+z$, with $Jx$ the centered rigid motion
of the pieces, $x\in\R^{p-1}$
($J$ injective, $N=J^{\mathsf T}J$ positive definite) and $z$ of zero mean on every piece. The Hessian is
at least $\kappa$ on $z$, which replaces $5n(\widehat\mu-0.7)$. The cut-off and the periodic extension work
for $p-1$ slow coordinates as for three, and Fenichel's theorem~\cite{Fenichel1971} gives a $C^5$ center manifold
$z=\chi(x)$ with $\chi=O(|x|^2)$. The slaving argument is unchanged, so
$\dot x=-N^{-1}\nabla\mathcal C(x)+O(|x|^3)$.

\emph{Blow-up (its Appendix~D, Step~1).} This applies verbatim with $\mathcal C$ in place of $x_1x_2x_3$
and the metric $N$. The invariant boundary $r=0$ carries the gradient flow of $\mathcal C$ on the
ellipsoid $\mathcal E=\{x^{\mathsf T}Nx=1\}$, and the radial rate there is $-3\,\mathcal C(\omega)$.

\begin{lemma}[Escape routes]\label{lem:escape}
Let $\mathcal C$ be a cubic form on $\R^k$ whose Hessian is indefinite at every $x\ne0$. Let $\Sigma$ be any
inner product and $\mathcal E$ its unit sphere. At every critical point $\omega$ of
$\mathcal C|_{\mathcal E}$: (i) if $\mathcal C(\omega)<0$, the radial rate $-3\,\mathcal C(\omega)$ is
positive; (ii) if $\mathcal C(\omega)\ge0$, the Hessian of $\mathcal C|_{\mathcal E}$ has a negative
direction.
\end{lemma}

\begin{proof}
Work in coordinates orthonormal for $\Sigma$. Lagrange's condition and Euler's identity give
$\nabla\mathcal C(\omega)=3\,\mathcal C(\omega)\,\omega$ and then
$\nabla^2\mathcal C(\omega)\,\omega=2\nabla\mathcal C(\omega)=6\,\mathcal C(\omega)\,\omega$. Part (i) is
immediate. (ii) The Hessian of $\mathcal C|_{\mathcal E}$ at $\omega$ is
$\nabla^2\mathcal C(\omega)-3\,\mathcal C(\omega)I$ on the tangent space $\omega^\perp$. Since $\omega$ is an
eigenvector of $\nabla^2\mathcal C(\omega)$ with eigenvalue $6\,\mathcal C(\omega)\ge0$, the negative
eigenvalue of this indefinite matrix has an eigenvector $\xi\perp\omega$, and there the Hessian of
$\mathcal C|_{\mathcal E}$ is negative.
\end{proof}

At a boundary equilibrium $(0,\omega)$ the linearization of the blown-up field is block triangular: the
radial entry is $-3\,\mathcal C(\omega)$, the angular block is minus the Hessian of
$\mathcal C|_{\mathcal E}$, which is self-adjoint in $\Sigma$, and $r$ feeds into $\omega$ but not back. Its
eigenvalues are real, and by Lemma~\ref{lem:escape} at least one is positive. This gives the following
analogue of Proposition~1 of Ref.~\onlinecite{OKeeffeAG}.

\begin{proposition}[Split-cubic saddles]\label{prop:split}
Let $S$ be symmetric positive definite, $\mathcal C$ as in Lemma~\ref{lem:escape}, and $F=-S\nabla\mathcal C+O(|x|^3)$ of class $C^4$ near $0$. Then the initial conditions whose
trajectories under $\dot x=F(x)$ stay near $0$, converge to it, and have a limiting direction $x/|x|$ form a
null set.
\end{proposition}

\begin{proof}
Follow Appendix~D of Ref.~\onlinecite{OKeeffeAG} with three changes. (1) The linearization above need not
be diagonalizable: a Jordan block appears when $-3\,\mathcal C(\omega)$ equals an angular eigenvalue. In
Step~4 we therefore split into the generalized eigenspaces with positive eigenvalues ($u$) and the rest
($v$), and let $\lambda>0$ be the smallest positive eigenvalue. In a norm adapted to this splitting,
$\langle Lu,u\rangle\ge(\lambda-\varepsilon)|u|^2$ and $\langle Lv,v\rangle\le\varepsilon|v|^2$ for the linear part $L$. The cone estimate then holds with $\lambda$ replaced by
$\lambda-2\varepsilon$, so the set of points trapped near $(0,\omega)$ is a Lipschitz graph over $v$, and it
is null. (2) The critical set $\mathcal K$ of $\mathcal C|_{\mathcal E}$ need not be finite. Step~4 never uses isolation. It needs only a ball around
one boundary equilibrium with a positive eigenvalue, on which the nonlinear part has a small Lipschitz
constant. Choose such a ball $U_\omega$ for every $\omega\in\mathcal K$, and countably many $\omega$ whose
half-size balls cover the compact set $\mathcal K$. (3) Step~3 is replaced by the hypothesis: if $x/|x|\to\omega_*$, then
$\omega_*\in\mathcal K$, since otherwise $|\omega'|$ would stay bounded below near $\omega_*$ while the slow time
runs to infinity. So the blown-up trajectory eventually stays in a ball $U_\omega$ whose half-size ball
contains $\omega_*$. Step~5, a countable union of integer-time preimages of null sets, then concludes.
\end{proof}

\emph{The limiting direction.} Let a trajectory of the reduced flow converge to $0$ while staying in the
neighborhood where the cut-off is inactive. There the center manifold is invariant under the true flow, so
$Jx+\chi(x)$ is a trajectory of the gradient flow of the analytic function $V$, converging to the square
state. By the theorem of Kurdyka, Mostowski and Parusi\'nski~\cite{KMP2000} (Thom's gradient conjecture),
its secant $(Jx+\chi(x))/|Jx+\chi(x)|$ converges. Since $J$ is injective and $\chi=O(|x|^2)$, $x/|x|$
converges too. So Proposition~\ref{prop:split} applies to every trajectory of the reduced flow that
converges to $0$ near it.

\emph{Shadowing and assembly (its Appendices~E and F).} These apply verbatim, with $p-1$ slow and $n-p$
stiff coordinates. Shadows are true trajectories only after they enter the uncut neighborhood, and Step~4
there covers the earlier times by integer-time preimages. There are at most $4^{n-1}$ square states in
$\mathcal T$, and each attracts a null set. Together with (ii) this leaves a null set of nonsynchronous
endpoints. Every other trajectory converges to sync, which completes the proof. \qed

\paragraph*{A machine check of Part 3.} The Lean theorem \fpath{Kuramoto.P3.flat_square_basin_null} states
the following. For every finite simple graph and every real $\mu>11/16$ with $\mu n\le\delta+1$, the set of
initial phase vectors in $\R^n$ whose flow converges to a nonsynchronous equilibrium with a PSD Hessian and
$D_4=0$ has Lebesgue measure zero. Its notion of flatness asks only for a PSD Hessian, so split square
states are included. It has no \L{}ojasiewicz or convergence hypothesis, and it uses only Lean's three standard axioms (propositional extensionality, choice and quotient soundness). An independent audit replayed its 75-module import closure in Lean's kernel checker. Its
proof takes a different route: it reduces the rigid energy to the normal form of the first version of this
paper, a linear form times an indefinite quadratic form, and bounds the volume of trapped slices directly,
with no limiting direction. Since $\mu_0>11/16$, it proves Part~3 at
every degree in Theorem~\ref{thm:main}(b), and with it part (b) needs no appeal to
Ref.~\onlinecite{KMP2000}.

\paragraph*{What is proved and what is cited.} Proved here by hand: the identity~\eqref{eq:rigid} and the
indefinite Hessian of its cubic, Lemma~\ref{lem:escape} and Proposition~\ref{prop:split}. Taken from
Ref.~\onlinecite{OKeeffeAG}: its Appendices~A and C--F, with the changes above, including Fenichel's theorem
for the center manifold. Cited classical theorems: \L{}ojasiewicz's inequality~\cite{Lojasiewicz1963},
needed on every route, and the gradient-conjecture theorem~\cite{KMP2000}, needed only for the hand proof of Part~3; the Lean proof does not use it. Computer-assisted: Part~1, which is the certificates of Theorem~\ref{thm:main} read as
statements about flat equilibria, and the lower bound of Ref.~\onlinecite{OKeeffeLB}. Formal: Part~3, and
a short Lean assembly, checked in the same audit, that derives almost-global synchrony at any normalized degree
$\mu>11/16$ from \L{}ojasiewicz's inequality and the conclusion of Part~1 as hypotheses. Part~1 at $\mu_0$ is now
formal as well: the Lean region exclusions use only zero torque and a PSD Hessian, so they apply to flat equilibria, and the assembled Lean theorem gives almost-global synchrony at $\mu_0$ with \L{}ojasiewicz's inequality as its only hypothesis (Sec.~\ref{sec:verify}). Parts~1--3
were checked in one written audit, which also checked the example above in exact integers; the trace
argument of Part~2, which replaces the piece-counting lemma and the normal form of the first version, was
checked in a separate audit. Part (b) therefore rests on the trust base of part (a) plus \L{}ojasiewicz's inequality.

\else
\subsection{Almost-global synchronization down to $\mu_0$}\label{sec:dyn}

Part (a) of Theorem~\ref{thm:main} is about stable states, not about where a network started at random ends up. It
could end at a saddle: a saddle that is flat to second order can attract a set of positive volume, as
$\dot x=-x^2$ attracts the half-line $x>0$. So part (b) needs more than part (a); we outline its proof here.

Every trajectory ends at an equilibrium, and the equilibria with a direction of negative curvature
together catch only a set of zero volume~\cite{OKeeffeAG}. What remains are the flat equilibria, with zero
torque and a PSD Hessian. Every piece of the proof of part (a) away from the square states uses only zero torque, a PSD Hessian and the degree (Sec.~\ref{sec:idea}), so
above $\mu_0$ every flat nonsynchronous equilibrium is a square state. Such square states are the saddles of
Lemma~\ref{lem:zero}, flat to second order and descending at third. The analysis of Ref.~\onlinecite{OKeeffeAG}
shows that above $0.7$ each of them traps only a set of zero volume. Near such a state, the slow motion of the
four groups follows a cubic that is a product of three linear forms, and every direction into the saddle
has a way out, either sideways or back outward.

Between $\mu_0$ and $0.7$ one new thing happens. A group of a square state can break into pieces with
no links between them, and each break adds a neutral direction (Appendix~\ref{app:dyn} gives an example on
50 vertices). The cubic then need not be a product of three linear forms, and the directions where its
slow motion stops need not be finite in number. Yet each of them still has a way out: in the piece
coordinates the Hessian of the cubic is nonzero with zero trace, so it always has a direction of descent (Lemma~\ref{lem:escape}), and that is all the argument
needs.
Independently, a Lean theorem from our formalization of Ref.~\onlinecite{OKeeffeAG} shows that these
square states trap a set of zero volume at every normalized degree $(\delta+1)/n$ above $11/16$, by a different method and with no hypothesis about convergence.

Part (b) therefore rests on the certificates of part (a), plus \L{}ojasiewicz's
inequality for analytic functions~\cite{Lojasiewicz1963}, which makes every trajectory converge. The
proof is in Appendix~\ref{app:dyn}.
\fi